\documentclass[compsoc,conference,a4paper,10pt,times]{IEEEtran}

\usepackage{amsmath}
\usepackage{amssymb}
\usepackage{dsfont}    %
\usepackage{amsthm}
\usepackage{graphicx}
\usepackage{booktabs}
\usepackage{microtype}
\usepackage{xcolor}
\usepackage{cite}
\usepackage{textcomp}
\usepackage[colorlinks=true,urlcolor=black]{hyperref}

\usepackage{tikz}
\usepackage{mathtools}
\usepackage{enumitem}

\makeatletter
\let\IEEEmakecaption\@makecaption
\makeatother
\usepackage{subcaption}
\makeatletter
\AddToHook{begindocument/end}{\let\@makecaption\IEEEmakecaption}
\makeatother

\usepackage{comment}
\usepackage{soul}
\usepackage{multirow}
\usepackage{adjustbox}
\usepackage{makecell}
\usepackage[ruled,vlined]{algorithm2e}
\usepackage{float}   %

\usepackage[capitalize,noabbrev]{cleveref}
\usepackage[disable,textsize=tiny]{todonotes}

\newcommand{\topic}[1]{\noindent\textbf{#1}}

\newif\ifshowedits
\showeditstrue
\ifshowedits
    
\else
    
\fi

\usepackage{tcolorbox}
\tcbuselibrary{skins}
\definecolor{boxaccent}{HTML}{1F3A5F}
\definecolor{findback}{HTML}{F7F7F7}
\tcbset{
  resultbox/.style={
    enhanced, arc=0pt, outer arc=0pt,
    boxrule=0pt, leftrule=2.4pt,
    colframe=boxaccent,
    left=5pt, right=5pt, top=3.5pt, bottom=3.5pt,
    before skip=7pt, after skip=7pt,
    fontupper=\small,
  }
}
\newcommand{\boxlabel}[1]{%
  {\sffamily\bfseries\footnotesize\color{boxaccent}\MakeUppercase{#1}}\hspace{0.6em}}
\newcounter{finding}
\newtcolorbox{findingbox}[1][]{%
  resultbox, colback=findback,
  borderline north={0.4pt}{0pt}{boxaccent!35},
  borderline south={0.4pt}{0pt}{boxaccent!35},
  before upper={\refstepcounter{finding}\boxlabel{Takeaway~\thefinding}},
  #1
}

\newtheorem{definition}{Definition}
\newtheorem{proposition}{Proposition}
\newtheorem{assumption}{Assumption}

\newcommand{\ourmethod}{DASS}

\newcommand{\depth}{\rho}
\newcommand{\dunc}{\rho_{u}}
\newcommand{\dnov}{\rho_{n}}
\newcommand{\pos}{\mathrm{pos}}

\newcommand{\ind}[1]{\mathds{1}[#1]}

\newcommand{\ourtitle}{%
    What You See Is What You Fix: \\
    Measuring the Blind Spots of Concept Drift Adaptation
}

\begin{document}
\bstctlcite{IEEEexample:BSTcontrol} %

\title{\ourtitle}
\author{%
    \IEEEauthorblockN{
        Eunjin Roh\IEEEauthorrefmark{1},
        Yigitcan Kaya\IEEEauthorrefmark{2},
        Christopher Kruegel\IEEEauthorrefmark{3},
        Giovanni Vigna\IEEEauthorrefmark{3}, and 
        Sanghyun Hong\IEEEauthorrefmark{1}}
    \IEEEauthorblockA{
        \IEEEauthorrefmark{1}Oregon State University, 
        \IEEEauthorrefmark{2}Indiana University Bloomington, 
        \IEEEauthorrefmark{3}University of California, Santa Barbara.
    }
}

\maketitle

\begin{abstract}
Machine learning-based malware detectors
degrade in performance over time as malware and benign software evolve, a phenomenon
known as \emph{concept drift}.
While a decade of research has produced
numerous adaptation techniques to keep a detector reliable by updating it with new samples,
some malware is still missed after the update.
In this paper, we study why.
We first show that these techniques,
despite their differences, rely on two assumptions:
that a detector is uncertain about its false negatives---the malware it misses---and
that these false negatives are novel compared to its training data.
To evaluate how well these assumptions hold,
we design two metrics, one for each assumption, and conduct a measurement study
on four malware datasets widely used in prior work.
We find that neither assumption always holds:
a detector is confident about some of its false negatives,
and many are no more novel than the other incoming samples.
We further analyze these samples and find causes
that lie in the datasets themselves rather than in the techniques;
for example, some malware has features identical to those of earlier benign samples.
These findings indicate a gap in
how reliability under concept drift is measured.
Existing measures do not show whether a detector
can discover its false negatives within a limited review budget.
We call this ability failure discoverability.
To demonstrate the gap, we build DASS,
a test instrument that selects among existing adaptation techniques.
DASS comes close to the best of them in detection performance on every dataset,
yet its review does not reliably discover false negatives that remain after its updates.
We finally discuss practical ways to improve the failure discoverability of adaptation techniques.
\end{abstract}

\begin{IEEEkeywords}
Malware Detection, Machine Learning, Concept Drift, Drift Adaptation, Reliability
\end{IEEEkeywords}

\section{Introduction}
\label{sec:intro}

\noindent
Recent years have seen a substantial increase
in the volume and diversity of malware,
beyond what security analysts can handle manually.
As a result, machine learning (ML)-based malware detectors
have become a widely deployed defense
in commercial security services%
~\cite{aws2026guardduty, ms2026defender, crowdstrike2026falcon}.
However, once deployed, these detectors face \emph{concept drift}%
~\cite{schlimmer1986beyond}.
Malware and benign software evolve
as new malware families emerge,
software behaviors change, and platforms evolve.
As deployment data diverges from training data,
the performance of a detector degrades%
~\cite{jordaney2017transcend, pendlebury2019tesseract, chen2023continuous}.

To address concept drift, researchers have proposed
adaptation techniques that update a detector with new samples.
Active learning (AL) retrains the detector
on a few samples labeled by an analyst%
~\cite{pendlebury2019tesseract, zhang2020enhancing, chen2023continuous}.
Pseudo-labeling retrains the detector on its own confident predictions%
~\cite{xu2019droidevolver, kan2021investigating, alam2025adapt},
and test-time training (TTT) adapts it
to incoming samples without labels%
~\cite{sun2020testtime, roh2025madcat}.
These techniques have improved detection performance,
as measured by the F1 score over the deployment%
~\cite{pendlebury2019tesseract, chen2023continuous, alam2025adapt}.
Despite these advances, an updated detector still misses malware.
On KronoDroid, an Android malware dataset~\cite{guerra2021kronodroid},
each technique we evaluate corrects only 45.6--64.0\%
of the 8{,}339 malware samples that the detector misses without updates,
and 837 remain missed across all evaluated techniques.

In this work, we conduct a systematic study of
the \emph{blind spots} of concept drift adaptation%
---the malware samples that remain missed
across the adaptation techniques we evaluate.
Specifically, we ask:
\emph{Why do these samples remain missed despite adaptation?}
Rather than proposing another technique to improve detection performance,
we study the assumptions underlying the signals
used to guide existing techniques.
We hypothesize that some false negatives remain missed
because they do not exhibit the properties
that existing techniques use to guide adaptation.

We identify two assumptions about false negatives
that influence the effectiveness of these signals.
\textbf{Assumption 1 (A1):}
When a detector misses malware (a \emph{false negative}),
it tends to be uncertain about its prediction.
\textbf{Assumption 2 (A2):}
False negatives tend to be novel,
differing substantially from the training data.
We categorize the techniques by the assumptions
most relevant to the signals they use.
AL uses uncertainty to select samples for labeling,
while pseudo-labeling uses confidence to select predictions for retraining.
AL benefits when false negatives are uncertain,
while pseudo-labeling risks reinforcing errors
when false negatives are confidently classified as benign.
TTT adapts the detector to incoming inputs without labels;
we examine whether novelty predicts which false negatives it corrects.

To assess how well A1 and A2 hold,
we design metrics that rank incoming samples by uncertainty and novelty
and measure where false negatives fall in each ranking.
We conduct a comprehensive measurement study
on four widely used benchmark datasets across two platforms:
BODMAS~\cite{yang2021bodmas} and EMBER2024~\cite{joyce2025ember2024} for Windows,
and APIGraph~\cite{zhang2020enhancing} and KronoDroid~\cite{guerra2021kronodroid} for Android.
Together, these datasets contain 2.5 million samples
over 104 deployment periods, spanning up to eight years.

\emph{We find that a detector is confident about many of its false negatives.}
For instance, on APIGraph, the detector predicts 89.7\% of its false negatives
as benign with high confidence.
We call these samples \emph{confident misses}.
AL rarely selects them for labeling,
while pseudo-labeling incorporates many of them into training
with incorrect benign labels.
Most remain missed after adaptation.

\emph{We also find that false negatives are often no more novel
than other incoming samples.}
On APIGraph, on average, two-thirds of the incoming samples
are more novel than a false negative.
TTT corrects novel false negatives no more often than other false negatives.
Moreover, more than half of the confident misses are not novel either.
A large fraction of false negatives thus lack the properties
captured by A1 and A2.
These samples are difficult to identify through uncertainty and novelty alone,
even when adaptation improves overall detection performance.

We further examine these false negatives.
Prior work attributes missed malware to new families%
~\cite{yang2021cade, chen2023continuous}
or to unreliable labels~\cite{zhu2020measuring}.
\emph{We find that many confident misses occur in established malware families
and have labels supported by antivirus detections.}
On KronoDroid, only 5.0\% of confident misses occur
within the first year of their family's appearance in the dataset.
Antivirus engines flag confident misses as often as
correctly detected malware from the same family.
Instead, a detector initially detects a family
but misses more of its samples as the family evolves.
For instance, the detector confidently misses none of the samples
of the Locker/SLocker ransomware family in 2014,
but this fraction rises to 67.2\% in 2016,
when a new variant dominates the family.
\emph{We also find malware that a detector cannot distinguish from benign software.}
On APIGraph, 49 malware samples from a single month
have exactly the same features as a benign app.
Since the detector receives identical inputs,
it cannot detect this malware without flagging the benign app.
These findings point to limitations in the data and features
available to the detector, rather than simply the emergence
of new malware families or unreliable labels.

Our findings reveal a gap in how detector reliability
is measured under concept drift.
Prior work considers a detector reliable when it makes few errors
or when its confidence separates incorrect from correct predictions.
Neither criterion tells us whether an analyst can find false negatives
within a limited review budget.
We therefore propose \emph{failure discoverability},
the probability that the samples an analyst reviews in a deployment period
contain at least one false negative.
Under this measure, reliability requires a high probability of discovery
in every period that contains false negatives.
\emph{We find that the techniques we evaluate do not reliably expose
persistent false negatives under limited review budgets.}
On KronoDroid, an analyst must review the 400 most uncertain samples
out of roughly 950 samples per three-month deployment period
to reliably find the malware that remains missed across the evaluated techniques.
To test whether a defender who uses both uncertainty and novelty
can do better, we build \ourmethod{}, a test instrument
that selects among existing techniques in each period.
\ourmethod{} achieves an F1 score close to that of
the best technique on every dataset.
Yet on KronoDroid, its selected samples contain persistent false negatives
with an average probability of only about one in four.
Finally, we discuss ways to improve the reliability of existing techniques,
such as letting AL select not only the most uncertain samples
but also samples spread across the feature space.

\smallskip
\topic{Contributions.}
Our contributions are as follows:
\begin{itemize}[
    noitemsep,
    topsep=0.1em,
    leftmargin=1.4em]
    \item We identify two assumptions about false negatives
    that underlie the uncertainty and novelty signals
    used in concept drift adaptation.
    We design metrics to measure the extent to which each assumption holds.
    \item We conduct a systematic study on four benchmark datasets
    spanning Windows and Android.
    Neither assumption holds
    for a large fraction of false negatives.
    \item We characterize these false negatives and show that
    the emergence of new malware families and unreliable labels
    do not fully explain them.
    Our findings point to limitations in data and features available to detectors.
    \item We propose failure discoverability as a measure of reliability
    and show that the evaluated techniques do not reliably expose
    persistent false negatives under limited review budgets,
    even when \ourmethod{}, a test instrument,
    selects among them using both uncertainty and novelty.
\end{itemize}

\section{Background and Related Work}
\label{sec:prelim}

\subsection{Concept Drift in Malware Detection}
\label{subsec:concept-drift}

ML-based malware detectors are trained on labeled malware and benign samples,
each represented by features extracted from the file or from its execution%
~\cite{arp2014drebin, onwuzurike2019mamadroid, zhang2020enhancing, anderson2018ember}.
Pendlebury \emph{et al.}\ show that the F1 score of such a detector
decays within months of deployment,
and that evaluations which ignore time
overestimate its performance~\cite{pendlebury2019tesseract}.
Recent work therefore trains a detector on the earliest data
and tests it on each later period, in time order%
~\cite{barbero2022transcending, chen2023continuous}.

\smallskip
\topic{Drift Types.}
Yang \emph{et al.}\ distinguish two major types
of concept drift~\cite{yang2021cade}.
In the first, the incoming samples belong to a new class
that is not in the training data.
In the second, they belong to an existing class,
but behave differently from the training samples of this class.
For malware, such classes are often \emph{families},
sets of samples that share the same code or behavior,
and the first type is then the arrival of a previously unseen family.
Prior work focuses on the first
and proposes techniques that detect the samples of new families%
~\cite{yang2021cade, chen2023continuous}.
In evaluations, they report the false negative rate of a detector
separately for the families in the training data
and for those that are not~\cite{yang2021bodmas}.

\smallskip
\topic{Labels.}
A defender needs the labels of the incoming samples
to tell how many errors a detector makes %
and to retrain it.
An analyst can label a sample by examining it manually,
but this does not scale to all incoming samples.
Researchers thus commonly derive labels from antivirus engines,
whose decisions reflect the analysis of their vendors~\cite{zhu2020measuring}.
However, these engines often disagree on whether a sample is malicious,
so prior work combines their decisions,
e.g., by a threshold on the number of engines that flag a sample~\cite{zhu2020measuring}.
In consequence, labels are delayed, often costly, and change over time%
~\cite{zhu2020measuring, wu2023from, botacin2025towards, braun2024understanding}.

\subsection{Drift Adaptation Techniques}
\label{subsec:adaptation-methods}

Drift adaptation involves monitoring the incoming samples,
reviewing some of them, and updating the detector.

\smallskip
\topic{Monitoring.}
\emph{Rejection} withholds the predictions of a detector
that are likely to be wrong.
For example, Transcend~\cite{jordaney2017transcend}
and its successor, Transcendent~\cite{barbero2022transcending},
score how well each sample fits its predicted class
relative to the training data,
and reject the predictions that fit poorly.
\emph{Drift detection} instead looks for incoming samples
that are novel compared to the training data, one by one or as a set.
CADE learns a contrastive embedding
in which samples of the same family lie close together,
and flags the samples that lie far from every known family~\cite{yang2021cade}.
Other techniques compare the incoming samples
with the training data as two sets,
by a distance between their feature distributions
such as the maximum mean discrepancy (MMD)~\cite{gretton2012mmd},
or by training a classifier to tell them apart%
~\cite{lopezpaz2017c2st, rabanser2019failing}.

\smallskip
\topic{Review.}
Because labels are costly, AL asks an analyst to review,
i.e., to label, only a few samples in each period~\cite{pendlebury2019tesseract}.
AL techniques differ in how they select these samples.
Most select the samples about which the detector is the most uncertain,
such as those with the highest entropy
of the predicted probability~\cite{settles2009active, gal2017deep}.
For malware detectors, Chen \emph{et al.}\ compute the uncertainty score
in an embedding learned with hierarchical contrastive learning~\cite{chen2023continuous}.
Other techniques select samples
that are representative of the incoming data,
e.g., by clustering them, so that the labeling budget 
is not spent mostly on outliers~\cite{settles2009active}.

\smallskip
\topic{Update.}
With labels, the detector is periodically retrained or fine-tuned%
~\cite{tsymbal2004the, gama2014a, monlinacoronado2023efficient, li2025revisiting}.
Without labels, prior work relies on pseudo-labeling, TTT,
or test-time adaptation (TTA).
Among the pseudo-labeling techniques~\cite{lee2013pseudo},
DroidEvolver maintains a pool of models
and updates them with their predictions as labels~\cite{xu2019droidevolver}.
However, Kan \emph{et al.}\ show that this self-training degrades over time,
as wrong pseudo-labels accumulate~\cite{kan2021investigating}.
More recent techniques, MORPH and ADAPT, refine
how the confident predictions are selected~\cite{alam2024morph, alam2025adapt}.
TTT adapts the detector on the incoming samples
with a self-supervised task, i.e., one that needs no labels~\cite{sun2020testtime},
such as reconstructing masked parts of an input~\cite{gandelsman2022testtime}.
MADCAT applies this task to malware features~\cite{roh2025madcat}.
TTA instead minimizes the entropy of the predictions
on the incoming samples, as in Tent,
so that the model becomes more confident
about them~\cite{wang2021tent, liang2025a}.
Prior work outside malware detection also proposes
to select among such updates automatically
in each period~\cite{bakirov2021automated}.

\subsection{Reliability Evaluation}
\label{subsec:reliability-eval}

Prior work evaluates the reliability of a detector under drift
by its detection performance or by its confidence.

\smallskip
\topic{Detection Performance.}
Prior work measures how well a detector performs
in each deployment period, e.g., by its F1 score.
Pendlebury \emph{et al.}\ summarize the F1 score over the periods
in a single metric, the area under time (AUT)~\cite{pendlebury2019tesseract},
which later studies adopt~\cite{zhang2020enhancing, barbero2022transcending}.
Other studies report the F1 score, the false positive rate,
and the false negative rate averaged over the periods%
~\cite{chen2023continuous, alam2024morph, alam2025adapt},
or the cumulative number of false negatives~\cite{alam2025adapt}.
When labels are scarce, the error rate of a model can also be estimated.
Garg \emph{et al.}\ estimate the accuracy under shift
from unlabeled data~\cite{garg2022leveraging},
and Kossen \emph{et al.}\ select which test samples to label
so that the error rate is estimated from few labels~\cite{kossen2021active}.

\smallskip
\topic{Confidence-Based Criteria.}
Other measures evaluate the confidence of a detector.
\emph{Calibration} compares the confidence
with the observed accuracy~\cite{guo2017calibration}.
Ovadia \emph{et al.}\ show that calibration degrades
as distribution shift increases~\cite{ovadia2019can},
and Li \emph{et al.}\ evaluate calibrated uncertainty estimates
for Android malware detectors under dataset shift~\cite{li2021uncertainty}.
\emph{Failure prediction} instead ranks the predictions by a confidence score
and reports the AUROC of the errors against the correct predictions%
~\cite{hendrycks2017baseline, corbiere2019addressing}.
\emph{Selective classification} rejects the least confident predictions
and reports the error rate of the remaining ones~\cite{geifman2017selective}.
For malware detectors, Transcend and Transcendent report
the predictions that rejection keeps and discards
separately for malware and benign samples%
~\cite{jordaney2017transcend, barbero2022transcending},
and Transcendent does so for each month. %
As rejection discards every prediction below a threshold,
the number of rejected samples is not set in advance.
More recently, Aurora defines reliability as 
whether the confidence of a detector ranks its errors~\cite{herzog2025aurora}.
Given a fixed labeling budget, it selects the most uncertain samples of a month
and reports what fraction of the month's errors these samples contain.
It counts the errors both on malware and on benign samples.

\smallskip
\topic{Missed Malware.}
Beyond these measures, a few studies examine
which malware a detector misses.
Chen \emph{et al.}\ examine whether their technique selects
the samples of the family that causes
the most false negatives in one period~\cite{chen2023continuous}.
Alam \emph{et al.}\ report, on one dataset,
how much malware it pseudo-labels
as benign in each month~\cite{alam2025adapt}.
Chow \emph{et al.}\ study the false negatives 
that are detected once the detector is retrained 
with the labels of the same month,
and explain them through feature attributions~\cite{chow2023drift}.
Unlike these studies, we systematically measure, on four datasets,
how uncertain and how novel the missed malware is,
the two signals that existing techniques rely on.

\begin{figure*}[t]
\centering
\begin{subfigure}[t]{0.4988\linewidth}
    \centering
    \includegraphics[width=\linewidth, trim=0 0 6.48bp 0, clip]{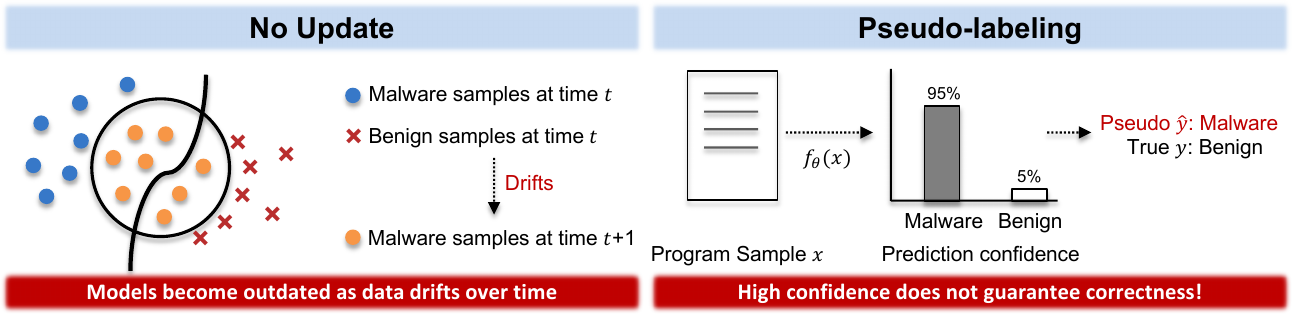}
\end{subfigure}%
\hspace{0.0024\linewidth}%
\begin{subfigure}[t]{0.4988\linewidth}
    \centering
    \includegraphics[width=\linewidth, trim=0 0 2.4bp 0, clip]{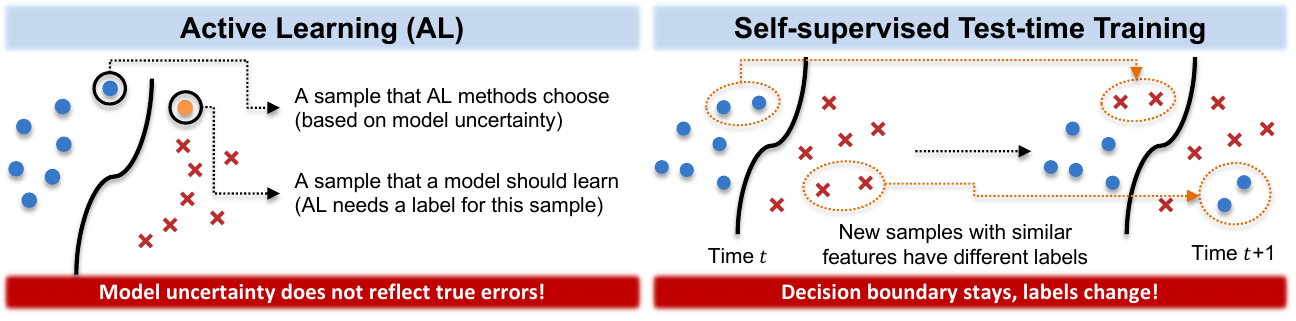}
\end{subfigure}
\caption{\textbf{Failure modes of adaptation techniques.}
From left to right:
a detector without updates misses new malware;
pseudo-labeling trains the detector on a confident but wrong prediction;
AL labels an uncertain sample and not the malware that the detector misses;
TTT leaves the decision boundary unchanged
when the new malware looks like the benign training samples.}
\label{fig:failure-modes}
\end{figure*}

\section{Threat Model and Assumptions}
\label{sec:problem}

\subsection{Threat Model}
\label{subsec:threat-model}

We consider a setting where a defender deploys
an ML-based malware detector
while malware and benign software change over time,
following prior work~\cite{pendlebury2019tesseract, yang2021cade, chen2023continuous}.
The defender first trains a detector $f_0$
on labeled data $D_0$ and deploys it over periods $t = 1, \dots, T$.
For a sample $x$ with label $y(x) \in \{0, 1\}$, where 1 denotes malware,
the detector outputs the probability $p(x) \in [0, 1]$ that $x$ is malware
and predicts $\hat{y}(x) = \ind{p(x) \geq 0.5}$.
In period $t$, a set $D_t$ of unlabeled samples arrives.
The defender computes their features
and has the detector's predictions on them. %
The defender may run an adaptation technique in \S\ref{subsec:adaptation-methods}:
they monitor whether $D_t$ differs from the past,
select at most $m$ samples for an analyst to label,
the \emph{review budget}, and update the detector to $f_t$.
We assume that the analyst and the feature extraction are trusted,
and we take the labels of the datasets as ground truth.

We focus on the \emph{false negatives},
the security failure where the detector %
in period $t$ predicts malware as benign,
\begin{equation}
\label{eq:missed}
    M_t = \{x \in D_t : y(x) = 1,\; \hat{y}(x) = 0\}.
\end{equation}
During adaptation, the defender wants to correct the detector on these samples.
To do so, they rely on two signals:
the uncertainty of the detector's predictions,
which tells them where to get labels,
and the novelty of the incoming samples,
which lets them update without labels.
We call an adaptation technique \emph{reliable}
when its signals point to these false negatives,
and evaluate this in \S\ref{sec:a1}--\S\ref{sec:reliability}.

\smallskip
\topic{Out of Scope.}
We do \emph{not} consider an adversary 
who knows the detector and deliberately crafts samples against it,
or one who poisons the labels or the updates.

\subsection{Assumptions Behind Drift Adaptation}
\label{subsec:assumptions}

ML-based adaptation techniques rely on assumptions about the data,
regardless of the application.
Prior work~\cite{jordaney2017transcend, barbero2022transcending, yang2021cade,
							  pendlebury2019tesseract, zhang2020enhancing, chen2023continuous,
							  xu2019droidevolver, alam2024morph, alam2025adapt, roh2025madcat}
applies these techniques to malware detection and expects the same assumptions to hold.
It is important to understand them,
because malware that does not satisfy these assumptions
falls into a \emph{blind spot}.
A technique cannot find such malware,
and improving the technique does not help.
We analyze these assumptions and find that
existing techniques rely on the following two.

\begin{assumption}[A1: Uncertainty]
\label{asm:a1}
The detector is uncertain about its false negatives, the malware that it misses.
\end{assumption}

\begin{assumption}[A2: Novelty]
\label{asm:a2}
The detector's false negatives are novel compared to the training data.
\end{assumption}

\smallskip
\topic{Mapping to Adaptation Techniques.}
These assumptions imply that 
the malware a detector misses is expected to 
lie near its decision boundary (A1) or away from its training data (A2).
We now analyze the classes of techniques in \S\ref{subsec:adaptation-methods} 
and show in Table~\ref{tab:mapping} which assumptions each relies on.
AL, pseudo-labeling, and rejection rely on A1.
AL sends the most uncertain samples to an analyst,
and rejection withholds their predictions;
both expect the false negatives to be among these samples.
Pseudo-labeling takes the most confident predictions as labels
and expects no false negatives among them.
TTT and drift detection rely on A2.
TTT adapts the detector to the incoming samples without labels,
and drift detection raises an alarm when their features change;
both expect the false negatives to be among the samples
that differ from the training data.
Entropy-based TTA relies on both,
as it adapts to the incoming samples and trusts its confident predictions.

\begin{table}[ht]
	\caption{\textbf{Existing adaptation techniques and the assumptions they rely on.}}
	\label{tab:mapping}
	\centering
	\footnotesize
	\setlength{\tabcolsep}{3.5pt}
	\resizebox{\linewidth}{!}{%
	\begin{tabular}{@{}llcc@{}}
		\toprule
		\textbf{Class} & \textbf{Prior Work} & \textbf{A1} & \textbf{A2} \\
		\midrule
		Rejection & Transcend~\cite{jordaney2017transcend}, Transcendent~\cite{barbero2022transcending} & $\bullet$ & \\
		Drift detection & CADE~\cite{yang2021cade}, MMD~\cite{gretton2012mmd}, Rabanser \emph{et al.}~\cite{rabanser2019failing} & & $\bullet$ \\
		Uncertainty-based AL & Tesseract~\cite{pendlebury2019tesseract}, Chen \emph{et al.}~\cite{chen2023continuous} & $\bullet$ & \\
		Pseudo-labeling & DroidEvolver~\cite{xu2019droidevolver}, Kan \emph{et al.}~\cite{kan2021investigating}, MORPH~\cite{alam2024morph}, ADAPT~\cite{alam2025adapt} & $\bullet$ & \\
		Self-supervised TTT & TTT~\cite{sun2020testtime}, TTT-MAE~\cite{gandelsman2022testtime}, MADCAT~\cite{roh2025madcat} & & $\bullet$ \\
		Entropy-based TTA & Tent~\cite{wang2021tent} & $\bullet$ & $\bullet$ \\
		\bottomrule
	\end{tabular}%
	}
\end{table}

\smallskip
\topic{Failure Modes.}
In Figure~\ref{fig:failure-modes}, we show 
how three representative techniques, pseudo-labeling, AL, and TTT,
fail when their assumptions do not hold.
A1 fails for a false negative about which the detector is confident.
In this case, pseudo-labeling trains the detector
on the prediction as a label (second panel),
and AL does not select the sample for review (third panel).
A2 fails for a false negative whose features are similar
to those of benign samples in the training data.
TTT then has nothing to adapt to,
and the decision boundary does not move (rightmost panel).
The other classes in Table~\ref{tab:mapping} fail in the same way:
rejection as AL, drift detection as TTT,
and entropy-based TTA as both pseudo-labeling and TTT.
We analyze how prevalent these failures are
in the next sections.

\section{Measurement Design}
\label{sec:design}

\noindent
Prior work evaluates adaptation techniques by the detection performance after the update,
such as the F1 score or the false negative rate%
~\cite{pendlebury2019tesseract, chen2023continuous, alam2025adapt}.
But when the detector still misses malware, these metrics do not show \emph{why}.
The detector may miss malware because
the technique needs improvement, e.g., a larger review budget.
It may also miss malware because the malware does not satisfy
the assumptions that the technique relies on, i.e., it lies in a blind spot.
Here, we present the metrics we design to measure 
whether the two assumptions hold.

\subsection{Measuring A1 Failures}
\label{subsec:measuring-a1}

AL and pseudo-labeling rely on 
an \emph{uncertainty score} of the detector's prediction,
commonly the entropy of its predicted probability,
$u(x) = -p(x)\log p(x) - (1 - p(x))\log(1 - p(x))$.
The score is the highest when $p(x) = 0.5$ and zero when $p(x)$ is 0 or 1,
so a lower score means that the detector is more confident in its prediction.
The two techniques use this score differently.
AL labels the $m$ samples with the highest scores in a period,
so what matters is where a false negative ranks among the other samples.
On the other hand, pseudo-labeling takes every prediction
above a confidence threshold as a label,
so what matters is whether a false negative passes the threshold.
We therefore use two metrics:
the \emph{review depth} for AL and the \emph{confident miss rate} for pseudo-labeling.

\smallskip
We first define the position of a sample in its period.

\begin{definition}[Position]
\label{def:position}
Let $s$ be a score and $R$ a set of samples of a period.
The \emph{position} of a sample $x$ is the fraction of $R$ that scores higher,
\[
    \pos_s(x; R) = \frac{1}{|R|} \sum_{x' \in R} \ind{s(x') \succ s(x)},
\]
where $\ind{a \succ b}$ is 1 if $a > b$, $\tfrac{1}{2}$ if $a = b$, and 0 otherwise.
\end{definition}

It tells when AL reaches a sample: 
AL labels a sample at position 0 (the most uncertain one) first 
and a sample at position 1 last. 
Because a period has many false negatives,
we design a single metric (review depth) for all of them.

\begin{definition}[Review depth]
\label{def:depth}
The \emph{review depth} of a period $t$ is the average position
of its false negatives $M_t$ among the other samples of the period,
\[
    \depth_s(M_t; D_t \setminus M_t) = \frac{1}{|M_t|} \sum_{x \in M_t} \pos_s(x; D_t \setminus M_t).
\]
\end{definition}

We set $s\!=\!u$ and obtain the review depth under uncertainty, $\dunc$.
With $\dunc\!=\!0.1$, AL has to label 10\% of a period on average,
e.g., 1{,}000 of 10{,}000 samples, before it reaches a false negative.
With $\dunc\!=\!0.5$, uncertainty does no better than random review,
and with $\dunc\!>\!0.5$, it does worse.
The depth equals $1\!-\!\mathrm{AUROC}$ of the false negatives against the other samples
(Proposition~\ref{prop:auroc} in Appendix~\ref{appendix:metrics}),
so it does not depend on a particular review budget $m$.

\smallskip
\topic{Confident Miss Rate.}
We call a false negative a \emph{confident miss}
if the detector predicts it as benign with a confidence of at least $\tau_b$,
i.e., $p(x) \leq 1 - \tau_b$,
and the \emph{confident miss rate} is the fraction of such false negatives.
We set $\tau_b\!=\!0.95$, the base threshold of ADAPT~\cite{alam2025adapt} for benign pseudo-labels.
ADAPT adapts this threshold in every period, to 0.973--0.975 in our experiments.
We report both the review depth and the confident miss rate
as a low review depth does not necessarily imply a low confident miss rate.
If the detector is confident about almost every sample,
a false negative can be among the most uncertain samples of its period
and still have a confidence above $\tau_b$.
AL reaches it with few labels, and pseudo-labeling trains on it as benign.

\subsection{Measuring A2 Failures}
\label{subsec:measuring-a2}

Unlike techniques relying on uncertainty,
TTT and drift detection rely on the \emph{novelty} of the incoming samples,
i.e., how different their features are from those of the training data.
Most studies score novelty by a distance,
e.g., how far a sample is to the nearest class centroid
in a learned latent space~\cite{yang2021cade}.
But a distance depends on a representation 
and a metric that the analyst has to choose.
We instead follow a standard practice in ML~\cite{lopezpaz2017c2st, rabanser2019failing}:
we train a classifier $g_t$ on the features alone
to separate the training data of the detector (past)
from the incoming samples of period $t$ (current).
We then use its output $n_t(x) = g_t(x)$,
the estimated probability that $x$ is current, as the \emph{novelty score}.
We score every sample with a classifier that did not train on it,
so that the classifier cannot recognize the sample.
To validate our score, we also train the classifier
to separate the training data from a held-out part of it.

\smallskip
\topic{Review Depth.}
Similar to the review depth under uncertainty,
we define the review depth under novelty, $\dnov$,
by setting $s = n_t$ in Def.~\ref{def:depth}.
It is the average position of the false negatives
when the samples of a period are ranked from the most to the least novel.
If $\dnov$ is close to 0, the false negatives are 
among the most novel samples of their period.
If $\dnov\!=\!0.5$, novelty tells nothing about where they are,
and if $\dnov\!>\!0.5$, they look less novel than the others.

\smallskip
\topic{Low-Novelty Miss Rate.}
Here we define the low-novelty miss rate.
We call a false negative a \emph{low-novelty miss}
if its position under novelty is 0.5 or above,
i.e., at least half of the other samples of its period look more novel.
The \emph{low-novelty miss rate} is the fraction of such false negatives.
A rate of 50\% means that novelty tells nothing about them.

\subsection{Measurement Setup}
\label{subsec:setup}

\begin{table}[t]
	\caption{\textbf{Dataset statistics.}
		The columns describe the initial data,
		from which we draw a balanced training set.}
	\label{tab:datasets}
	\centering
	\footnotesize
	\setlength{\tabcolsep}{2.4pt}
	\resizebox{\linewidth}{!}{%
		\begin{tabular}{@{}llrrlrrl@{}}
			\toprule
			& \multicolumn{3}{c}{\textbf{Training}} & \multicolumn{4}{c}{\textbf{Deployment}} \\
			\cmidrule(lr){2-4} \cmidrule(l){5-8}
			\textbf{Dataset} & \textbf{Period} & \textbf{Size} & \textbf{Malware}
			& \textbf{Period} & \textbf{Size} & \textbf{Malware} & \textbf{Duration} \\
			\midrule
			BODMAS~\cite{yang2021bodmas}        & 2019.09    & 22{,}306  & 21.3\% & 2019.10--2020.09 & 96{,}522      & 50.0\% & 12 mo. \\
			EMBER2024~\cite{joyce2025ember2024} & 2023       & 634{,}551 & 50.0\% & 2024             & 2{,}187{,}715 & 50.1\% & 12 mo. \\
			APIGraph~\cite{zhang2020enhancing}  & 2012--2014 & 137{,}586 & 10.0\% & 2015--2018       & 168{,}800     & 10.1\% & 48 mo. \\
			KronoDroid~\cite{guerra2021kronodroid} & 2008--2011 & 31{,}074  & 10.5\% & 2012--2019       & 30{,}390      & 81.8\% & 32 qtr. \\
			\bottomrule
		\end{tabular}%
	}
\end{table}

\topic{Datasets.}
We use four malware datasets, publicly available from prior studies,
across two popular platforms, Windows and Android.
Table~\ref{tab:datasets} summarizes the dataset statistics.
For each dataset, we train the detector on the earliest data
and deploy it on the remaining data, split into periods.
We normalize features that are not binary to $[0, 1]$.
\begin{itemize}[topsep=0.1em,  itemsep=0.1em, leftmargin=1.4em]
    \item \textbf{BODMAS}~\cite{yang2021bodmas}
    contains Windows malware and benign programs
    collected from 2019.09 to 2020.09,
    represented by the EMBER features~\cite{anderson2018ember},
    which are extracted statically from a file.
    We use the first month for training the detector.
	We use a subset of the dataset in which each later month contains 
    the same number of malware and benign samples.
    \item \textbf{EMBER2024}~\cite{joyce2025ember2024}
    is a more recent dataset, collected from 2023.09 to 2024.12.
    We use its Windows files, represented by a later version of the EMBER features
    (2{,}568 dimensions, against 2{,}381 for BODMAS).
    It is the largest corpus, with 2.8 million samples.
    \item \textbf{APIGraph}~\cite{zhang2020enhancing}
    consists of Android apps collected between 2012 and 2018,
    represented by one-hot encoded Drebin features~\cite{arp2014drebin},
    likewise extracted without running the app.
    We use the monthly data of prior work~\cite{chen2023continuous},
    in which malware is $\sim$10\% of the samples,
    and train an initial model on the first three years.
    \item \textbf{KronoDroid}~\cite{guerra2021kronodroid}
    consists of Android apps collected from 2008 to 2019.
    We use its emulator set, with 469 static and dynamic features.
    The detector uses all of them.
    For the novelty score, we use 462 of them,
    the system-call counts and the permissions of an app,
    and exclude 7 that describe the file or its collection,
    as, e.g., a date lets the classifier
    separate past from current samples by the date alone.
    We use 3-month periods,
    as later ones have few samples~\cite{augello2025m2fd}.
    Unlike the others, its share of malware changes
    from 10.5\% in training to 81.8\% in deployment.
\end{itemize}

\smallskip
\topic{Malware Detectors.}
We use representative model architectures commonly adopted in the literature.
We use BinaryMLP~\cite{chen2023continuous} for APIGraph,
a fully-connected neural network for the Windows datasets (BODMAS and EMBER2024),
and BinaryMLP with the hidden layers of M2FD~\cite{augello2025m2fd} for KronoDroid.
All initial models are trained for 100 epochs with a learning rate of 0.003,
following prior work~\cite{chen2023continuous, alam2025adapt}.
We train each initial model on a class-balanced subset of the initial data,
for which we randomly downsample the larger class to the size of the smaller one.
We do not balance the deployment data,
and the updates do not rebalance the data they train on.
Without this procedure, the class ratio of the initial data 
determines the detector performance:
on KronoDroid, where malware is 10.5\% of the initial data,
a detector trained on all of it misses 94.6\% of the malware in deployment.
The initial model is trained once and used across all update methods,
so that differences arise from the update 
and not from the model or its training hyperparameters.

\smallskip
\topic{Adaptation Techniques.}
We evaluate five techniques---pseudo-labeling, TTT, and AL---%
which cover three classes in Table~\ref{tab:mapping}.
The other classes use the same signals:
rejection withholds the samples that AL would select,
drift detection relies on the novelty,
and entropy-based TTA combines the signals of pseudo-labeling and TTT.
(1) \emph{Original} uses the initial detector in every period, without any update.
(2) \emph{ADAPT}~\cite{alam2025adapt} is a pseudo-labeling update
that fine-tunes the detector on its high-confidence predictions.
(3) \emph{Latent-TTT} is self-supervised test-time training%
~\cite{gandelsman2022testtime, roh2025madcat}.
It masks a subset of the latent representation
and updates the encoder on unlabeled incoming data to reconstruct them,
while the classifier head remains fixed.
(4) \emph{AL-uncertainty}~\cite{chen2023continuous} 
labels the 50 most uncertain samples of each period 
and fine-tunes the detector with them.
(5) \emph{AL-random} is an adaptation of (4)
that labels 50 samples chosen uniformly at random.
Each method updates the detector on the pool of period $t$
and is evaluated on the pool of period $t+1$.
Note that each update fine-tunes the initial detector,
and not the model of the preceding period.

\begin{table}[!ht]
    \caption{\textbf{F1 scores of the adaptation techniques},
    averaged over the deployment periods.}
    \label{tab:f1}
    \centering
    \footnotesize
    \setlength{\tabcolsep}{3.2pt}
    \begin{tabular}{@{}lccccc@{}}
        \toprule
        \textbf{Dataset} & \textbf{Original} & \textbf{ADAPT} & \textbf{Latent-TTT} & \textbf{AL} & \textbf{Oracle} \\
        \midrule
        BODMAS     & 0.96 & 0.97 & 0.96 & 0.97 & 0.97 \\
        EMBER2024  & 0.96 & 0.96 & 0.86 & 0.96 & 0.96 \\
        APIGraph & 0.79 & 0.89 & 0.83 & 0.90 & 0.90 \\
        KronoDroid & 0.62 & 0.68 & 0.51 & 0.74 & 0.79 \\
        \bottomrule
    \end{tabular}
\end{table}

\smallskip
\topic{Detection Performance.}
Table~\ref{tab:f1} summarizes the F1 score of each technique,
averaged over the deployment periods
(Figure~\ref{fig:f1-time} in Appendix~\ref{appendix:f1-time} shows it over time).
Without updates, the detector reaches an F1 score of 0.96 on the two Windows datasets,
0.79 on APIGraph, and 0.62 on KronoDroid.
ADAPT and AL match or exceed these scores on every dataset,
while Latent-TTT falls below them on EMBER2024 (0.86) and KronoDroid (0.51).
\emph{Oracle} applies the best technique of each period,
which bounds what a selection among the techniques can reach.

\section{Uncertainty of Missed Malware}
\label{sec:a1}

\noindent
We now analyze whether A1 holds across datasets,
i.e., whether a detector is uncertain about the malware it misses.

\subsection{Prevalence of Confident Misses}
\label{subsec:prevalence}

\begin{table}[ht]
    \caption{\textbf{Uncertainty of the missed malware.}}
    \label{tab:a1-datasets}
    \centering
    \footnotesize
    \setlength{\tabcolsep}{4pt}
    \begin{tabular}{@{}lrrrr@{}}
        \toprule
        & \textbf{Missed} & \textbf{Review} & \textbf{Periods with} & \textbf{Confident} \\
        \textbf{Dataset} & \textbf{malware} & \textbf{depth} $\bar{\depth}_{u}$ & $\depth_{u} < 0.5$ & \textbf{miss rate} \\
        \midrule
        BODMAS     & 956       & 0.213 & 12/12 & 85.3\% \\
        EMBER2024  & 55{,}334  & 0.093 & 12/12 & 36.1\% \\
        APIGraph   & 1{,}395   & 0.196 & 47/48 & 89.7\% \\
        KronoDroid & 8{,}339   & 0.312 & 26/32 & 24.7\% \\
        \bottomrule
    \end{tabular}
\end{table}

\noindent
We first evaluate how uncertain a detector is
about the malware that it misses.
AL and pseudo-labeling decide from the predictions of the detector before an update:
which samples to send to an analyst, and which predictions to take as labels.
We therefore measure A1 on this detector, i.e., the initial detector without any update.
In each deployment period,
we take its predictions on the incoming samples
and identify the false negatives with the labels.
For these false negatives, we compute the two metrics: 
the review depth and the confident miss rate.

\smallskip
\topic{Overall Results.}
Table~\ref{tab:a1-datasets} summarizes our results.
We report the number of missed malware samples
and their review depth, averaged over the entire period.
We also report the number of periods in which the depth is below 0.5,
i.e., an analyst reaches the missed malware sooner
by reviewing in the order of uncertainty than at random,
and the confident miss rate.
We find the following.
(1) \emph{A1 holds on average.}
The detector is more uncertain about 
the malware it misses than about the other samples.
The review depth is 0.093--0.312,
and it is below 0.5 in 97 of the 104 periods.
But even a small depth is far from a practical review budget.
On BODMAS, a depth of 0.213 means that AL has to label
about 1{,}700 of the 8{,}000 samples of a month 
before it reaches a missed malware sample.
On KronoDroid, about 300 of the 950 samples of a quarter,
while we label 50 samples per period.
(2) \emph{A1 does not hold for a large part of the missed malware.}
The confident miss rate is 
24.7\% on KronoDroid, 
36.1\% on EMBER2024,
85.3\% on BODMAS, and 
89.7\% on APIGraph.
On BODMAS and APIGraph,
the detector predicts most of its missed malware
as benign with a confidence of at least 0.95.

\begin{figure}[ht]
	\centering
	\includegraphics[width=\linewidth]{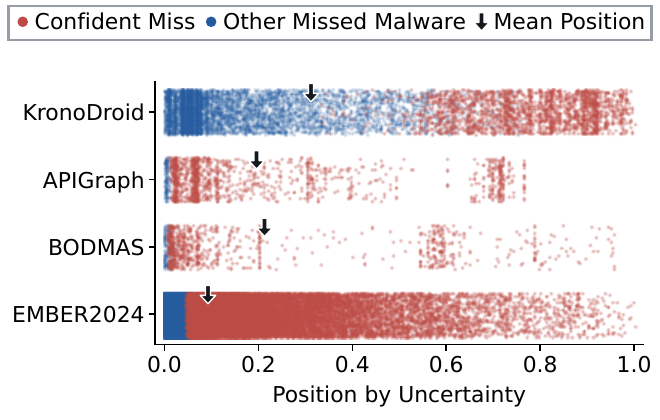}
	\caption{\textbf{Missed malware under uncertainty.}
		The position of each missed malware sample in the uncertainty ranking of its period,
		from the most uncertain to the least (0 to 1).
		The confident misses lie later than the other missed malware.
        }
	\label{fig:a1-position}
\end{figure}

\begin{figure*}[h]
    \centering
    \begin{subfigure}[t]{0.35\linewidth}
        \centering
        \includegraphics[width=\linewidth]{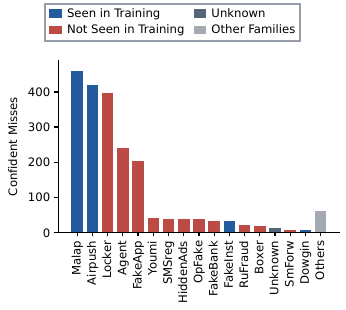}
        \caption{}
    \end{subfigure}\hfill
    \begin{subfigure}[t]{0.32\linewidth}
        \centering
        \includegraphics[width=\linewidth]{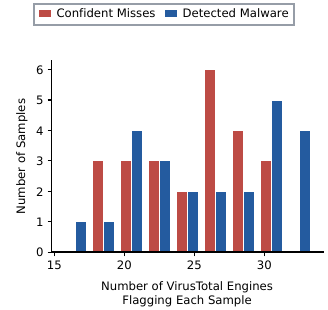}
        \caption{}
    \end{subfigure}\hfill
    \begin{subfigure}[t]{0.32\linewidth}
        \centering
        \includegraphics[width=\linewidth]{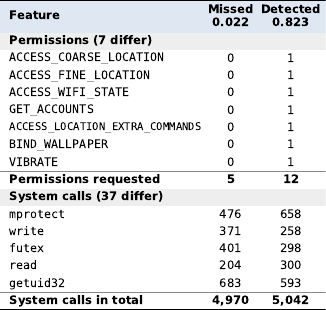}
        \caption{}
    \end{subfigure}
    \caption{\textbf{The confidently missed malware on KronoDroid.}
    (a) The number of confident misses in each family,
    and whether the family is present in the training data.
    (b) The number of antivirus engines that flag
    the missed and the detected sample of each pair.
    (c) Features in which a confidently missed \texttt{Airpush/StopSMS} sample
    differs from a detected sample of the same family and quarter:
    the permissions and the five system calls with the largest difference.}
    \label{fig:a1-anatomy}
\end{figure*}

\smallskip
\topic{Confidently Missed Malware.}
We next examine where the confident misses lie in the uncertainty ranking.
Figure~\ref{fig:a1-position} shows the position of each missed malware sample
in the uncertainty ranking of its period. %
We find that \emph{the confident misses lie 
beyond the reach of a review by uncertainty}.
On KronoDroid, their average position is 0.772, 
against 0.161 for the other missed malware,
i.e., the malware that the detector misses with a lower confidence:
AL would have to label about 730 of the 950 samples of a quarter 
to reach a typical one.
On BODMAS, their average position is 0.249, 
against 0.007 for the other missed malware:
AL reaches the other missed malware after 
about 60 of the 8{,}000 samples of a month,
and the confident misses only after about 2{,}000.
In Figure~\ref{fig:a1-appendix}a (Appendix~\ref{appendix:a1-more})
we also analyze the number of confident misses in each period
to see whether they persist.
We find that \emph{they do not go away as the deployment continues.}
On KronoDroid, they appear in all 32 periods, and across the four datasets, 
they are more than half of the missed malware in 63 of the 104 periods.
On APIGraph, their share rises 
from 69.5\% in the first year of the deployment to 96.8\% in the last.

\begin{findingbox}\label{find:prevalence}
\label{find:a1-finding-overall}
On average, a detector is uncertain about 
the malware that it misses, so uncertainty looks reliable. 
But it predicts a large part of this malware as benign 
with high confidence, and AL could not send them to an analyst.
\end{findingbox}

\subsection{Confident Misses After Updates}
\label{subsec:a1-review}

\noindent
We then ask whether adaptation techniques 
relying on uncertainty can address the confidently missed malware.
To check that our results are not artifacts of the detector,
we first train, on KronoDroid, the detector with three random seeds
and a gradient-boosted tree detector,
a model family widely used for malware detection~\cite{anderson2018ember, alam2025adapt}.
We find that the three runs share 
2{,}413 missed malware samples in common,
and the tree detector misses 1,747 (72.4\%) of these same samples
(see Appendix~\ref{appendix:detector-dependence} for details).

\begin{table}[ht]
    \caption{\textbf{Confident misses before and after an update.}
    AL would label the 50 most uncertain samples of each period.}
    \label{tab:a1-updates}
    \centering
    \footnotesize
    \setlength{\tabcolsep}{5pt}
    \begin{adjustbox}{width=\linewidth}
    \begin{tabular}{@{}lrrrr@{}}
        \toprule
        & & & \multicolumn{2}{c}{\textbf{Still Missed After}} \\
        \cmidrule(l){4-5}
        \textbf{Dataset} & \textbf{Confident Misses} & \textbf{Labeled by AL} & \textbf{AL} & \textbf{ADAPT} \\
        \midrule
        BODMAS     & 815       & 1  & 80.2\% & 53.8\% \\
        EMBER2024  & 19{,}989  & 0  & 91.1\% & 94.0\% \\
        APIGraph   & 1{,}251   & 13 & 93.2\% & 93.7\% \\
        KronoDroid & 2{,}063   & 0  & 67.6\% & 63.7\% \\
        \bottomrule
    \end{tabular}
    \end{adjustbox}
\end{table}

\smallskip
\topic{Overall Results.}
Table~\ref{tab:a1-updates} summarizes our results.
We report the number of confident misses,
how many of them are among the samples that AL would label,
and the share that a detector still misses after an update by AL and by ADAPT.
Our findings are:
(1) \emph{Most confident misses remain missed after an update.}
The updated detectors still miss 53.8--94.0\% of them.
(2) \emph{The updates correct the other missed malware instead.}
In seven of the eight cases, an updated detector misses a smaller share
of the other missed malware than of the confident misses.
(3) \emph{The F1 score does not show what remains missed.}
On KronoDroid, AL raises the F1 score from 0.62 to 0.74 in Table~\ref{tab:f1},
which suggests that the update works.
But the gain comes from the other missed malware, 
of which AL corrects 66.0\%,
while it corrects only 32.4\% of the confident misses.

\smallskip
\topic{AL and Pseudo-Labeling.}
We also examine why the confident misses remain missed.
\emph{AL does not label them.}
In Table~\ref{tab:a1-updates}, the 50 samples that it would label in each period
contain 14 of the 24{,}118 confident misses,
where 50 samples drawn at random would contain 135.
\emph{Pseudo-labeling trains the detector on them as benign samples.}
ADAPT takes the confident predictions of the detector as labels,
and 74.3\% of the confident misses in the update pools are among its labels.
We further examine whether these labels harm the detector.
If ADAPT trains on malware as benign,
the detector could miss similar malware more often afterwards.
We use the family labels of the datasets, which group similar malware,
and separate the families in which 
ADAPT pseudo-labels a sample as benign from the others.
On BODMAS, ADAPT raises the false negative rate of the former in the next period
from 2.04\% to 3.81\%, while that of the latter falls slightly (1.96\% to 1.87\%).
However, on APIGraph, the rate rises in both groups,
from 14.46\% to 20.86\% and from 6.68\% to 10.81\%.

\begin{findingbox}
\label{find:a1-review}
AL does not send the confidently missed malware to an analyst,
and pseudo-labeling trains the detector on it as benign.
Both can look effective as they improve the F1 score.
But most of this confidently missed malware 
stays missed even after the update.
\end{findingbox}

\subsection{Case Studies of Confident Misses}
\label{subsec:a1-families}

\noindent
We lastly ask what the confidently missed malware is.
Prior work attributes these missed cases to a few common causes:
the malware belongs to a new family~\cite{yang2021cade, chen2023continuous},
its label is unreliable~\cite{zhu2020measuring},
or its family has evolved~\cite{yang2021cade}.
We evaluate whether these causes explain the confident misses on KronoDroid.
The dataset offers, for each sample, its malware family
and the share of antivirus engines that flag it as malware,
which we call its \emph{detection ratio}.

\smallskip
\topic{New Families and Labels.}
We examine the first two causes.
Figure~\ref{fig:a1-anatomy}a shows the number of confident misses in each family.
We find that \emph{the confident misses belong to families
that the detector detects in the same period}.
Three families, \texttt{Malap}, \texttt{Airpush/StopSMS}, and \texttt{Locker/SLocker},
account for 61.9\% of the 2{,}063 confident misses.
For 1{,}270 of the 1{,}277 confident misses of these families (99.5\%),
the detector detects another sample of the same family in the same quarter.
Moreover, 45.0\% of the confident misses belong to families
that are present in the training data.
Figure~\ref{fig:a1-anatomy}b shows how many antivirus engines flag
a confident miss and a detected sample of the same family and quarter,
for 24 such pairs (Appendix~\ref{appendix:a1-cases}).
We find that \emph{the labels are as reliable 
for the missed samples as for the detected ones}.
The median detection ratio is 42.75\% for the missed samples
and 44.34\% for the detected ones,
and in eight of the 24 pairs, it is higher for the missed sample.

\smallskip
\topic{Family Evolution.}
We then examine the third one.
We measure, for the three families,
the share of each family’s malware that the detector confidently misses in each year.
We find that \emph{the confident misses appear as a family evolves}.
The detector confidently misses 0.6\% of \texttt{Malap} in 2013 and 27.1\% in 2014,
and none of \texttt{Locker/SLocker} in 2014 and 67.2\% in 2016.
Only 5.0\% of the confident misses occur in the first year of their family.
To see how such a sample differs from the ones that the detector still detects,
we manually compare the two samples of each of the 24 pairs.
We find that \emph{a confident miss can be as close to
a detected sample as another file of the same app}.
\begin{enumerate}[label=(\arabic*), topsep=0.1em, itemsep=0.1em, leftmargin=1.4em, labelsep=0.25em]
    \item \textbf{The same adware in different Android apps.}
    Airpush/StopSMS is an advertising component
    that comes inside otherwise ordinary apps~\cite{fsecure2026airpush}.
    We find two different apps that carry it,
    and the detector scores one 0.022 and the other 0.823.
    To see what causes the miss, 
    we compare their features (Figure~\ref{fig:a1-anatomy}c):
    the missed app lacks 7 permissions of the other.
    If we add four of them to the missed app,
    making the two apps closer,
    the detector still misses it, with a score of 0.039.
	The detector thus does not decide from what the adware does,
    but from the rest of the app that carries it.
    \item \textbf{A new variant of the same family.}
    Locker/SLocker is ransomware
    that locks a device or encrypts its files~\cite{fsecure2026slocker}.
    We find a new variant of it: samples with no service,
    i.e., a component of an app that runs in the background.
    Such samples do not exist in 2014 
    and are 91.8\% of the family in 2016.
    The detector misses 99.4\% of them, 
    against 18.4\% of the other samples.
    One may expect that the labels of the new variant fix this.
    But AL rarely asks for them.
    In the quarter where the variant appears,
    it makes up 457 of the 743 samples,
    yet only 11 of the 50 samples that AL selects are of this variant.
    A random selection would include 31.
    \item \textbf{The same app in two files.}
    Youmi is an advertising library
    bundled with apps~\cite{stevens2012investigating}.
    We find two files of the same app:
    they have the same package name
    and the same number of activities, services, and intent filters,
    and their sizes of 20\,MB differ only by $\sim$2\,KB.
    The detector scores one 0.010 and the other 0.927.
    To see what causes the miss, we compare their features:
    the two files request the same permissions
    and differ in 48 system-call counts
    and in three features that describe the file.
    These counts are recorded while an app runs in an emulator:
    the missed file makes 6{,}582 system calls and the other 9{,}293.
    The detector thus decides from
    how an app ran, not from what the app is.
    Of the 1{,}066 cases in which a quarter has several files of the same app,
    the detector detects one file and misses another in 118 (11.1\%),
    in 12 with high confidence.
\end{enumerate}

\begin{findingbox}
\label{find:a1-families}
In contrast to prior work, %
the confidently missed malware 
belongs to known families and has reliable labels.
It instead emerges within a family over time:
the detector detects a family at first
and later misses many of its samples with high confidence,
some of them as close to a detected sample as another file of the same app.
\end{findingbox}

\section{Novelty of Missed Malware}
\label{sec:a2}

\noindent
We next analyze whether A2 holds across datasets,
i.e., whether the malware that a detector misses looks novel.

\subsection{Prevalence of Low-Novelty Misses}
\label{subsec:a2-novelty}

\begin{table}[t]
    \caption{\textbf{Novelty of the missed malware.}}
    \label{tab:a2-novelty}
    \centering
    \footnotesize
    \setlength{\tabcolsep}{4pt}
    \begin{tabular}{@{}lrrrr@{}}
        \toprule
        & \textbf{Missed} & \textbf{Review} & \textbf{Periods with} & \textbf{Low-novelty} \\
        \textbf{Dataset} & \textbf{malware} & \textbf{depth} $\bar{\depth}_{n}$ & $\depth_{n} < 0.5$ & \textbf{miss rate} \\
        \midrule
        BODMAS     & 956       & 0.399 & 11/12 & 33.1\% \\
        EMBER2024  & 55{,}334  & 0.520 & 5/12  & 55.6\% \\
        APIGraph   & 1{,}395   & 0.676 & 4/48  & 77.1\% \\
        KronoDroid & 8{,}339   & 0.491 & 11/32 & 43.0\% \\
        \bottomrule
    \end{tabular}
\end{table}

\noindent
We evaluate how novel the malware that a detector misses looks.
Because novelty-based review and TTT decide from the inputs of a period,
we measure A2 on the incoming samples of each deployment period.
We compute the novelty score with a classifier
trained to tell the incoming samples from the past ones.
We then identify the false negatives of the initial detector
and compute the two metrics from their novelty scores:
the review depth and the low-novelty miss rate.
To check that this classifier does not simply memorize its training samples,
in which case it would separate two sets drawn from the same data,
we run it on two random halves of the past data:
its AUC is close to chance (0.462--0.514).
In deployment, its AUC is 0.729--0.964,
i.e., the classifier separates the samples only when there is a change
(see Appendix~\ref{appendix:discriminator} for details).

\smallskip
\topic{Overall Results.}
Table~\ref{tab:a2-novelty} summarizes our results.
We report the number of missed malware samples
and their review depth under novelty, averaged over the entire period.
We also report the number of periods 
in which the depth is below 0.5 and the low-novelty miss rate.
We find that:
(1) \emph{A2 does not hold on average on three datasets}.
The review depth is 0.491 on KronoDroid, 
0.520 on EMBER2024, and 0.676 on APIGraph,
where it is below 0.5 in only 4 of the 48 periods.
It means that reviewing by novelty 
finds the missed malware no faster than reviewing at random.
The missed malware also looks no newer than the malware that the detector detects:
against it alone, the depth is 0.523 on KronoDroid and 0.527 on EMBER2024.
BODMAS is the exception, with a depth of 0.399.
But even there, the analyst has to review 
$\sim$3{,}200 of the 8{,}000 samples of a month
before reaching a missed malware sample.
(2) \emph{Much of the missed malware does not look new.}
The low-novelty miss rate is 33.1--77.1\%:
over the four datasets, 54.2\% of the missed malware looks
less novel than half of the other samples of its period.
Part of it would be missed without any drift:
on held-out past data, the detectors miss 2.90\% of the malware,
a rate that accounts for 34.7\% of the misses in deployment.

\begin{figure}[t]
    \centering
    \includegraphics[width=0.95\linewidth]{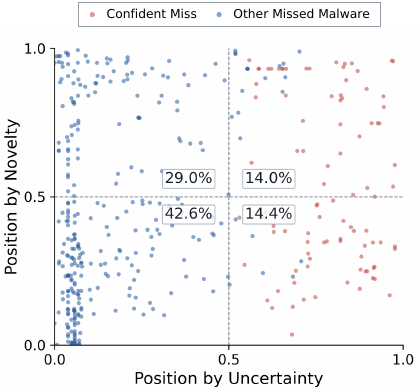}
    \caption{\textbf{Missed malware under uncertainty and novelty.}
    The position of each missed malware sample of KronoDroid
    in the uncertainty and the novelty ranking of its period,
    from the first to the last (0 to 1).
    The numbers are the shares of the missed malware in each quadrant.
    }
    \label{fig:a2-position}
\end{figure}

\smallskip
\topic{Overlap with Confident Misses.}
We next examine whether novelty covers 
the malware that uncertainty misses in the previous section.
Figure~\ref{fig:a2-position} compares, for KronoDroid,
the position of each missed malware sample 
under uncertainty and novelty, respectively.
We show that \emph{using both scores 
still leaves part of the missed malware out of reach}.
14.0\% of the missed malware lies in the later half under both signals,
29.0\% only under novelty, and 14.4\% only under uncertainty.
Over the four datasets, 
52.6\% of the confident misses in \S\ref{sec:a1} 
are also low-novelty misses.
One may expect that, as the data keep evolving,
the missed malware looks more novel
and becomes easier to find by novelty.
Our results on APIGraph show the opposite.
The incoming samples move away from the training data:
our classifier that computes the novelty score separates the two
with an AUC of 0.697 in the first month and 0.965 in the last.
Yet the low-novelty miss rate rises as well,
from 55.4\% in the first year to 85.8\% in the last.

\begin{findingbox}
\label{find:a2-novelty}
Unlike uncertainty, reviewing by novelty finds the missed malware
no faster than reviewing at random on most datasets.
Novelty also does not make up for uncertainty:
much of the missed malware, including many confident misses,
looks like the training data.
\end{findingbox}

\subsection{Low-Novelty Misses After Updates}
\label{subsec:a2-methods}

\noindent
We ask whether existing adaptation techniques
relying on novelty can address the malware that a detector misses.
They do so in three ways.
(1) By finding it: drift detection selects 
the most novel samples for review~\cite{yang2021cade}.
We review 50 samples of each period,
the budget of the uncertainty-based AL,
and count the missed malware samples among them.
(2) By telling when the detector misses more of it:
drift detection raises an alarm when the MMD
between the samples of two periods is large~\cite{gretton2012mmd, rabanser2019failing}.
We test if a larger MMD comes with
a larger difference in their false negative rates,
i.e., the share of malware that the detector misses.
(3) By correction:
TTT adapts the detector to the incoming samples~\cite{roh2025madcat}.
We measure the share of the missed malware 
that the updated detector detects.

\smallskip
\topic{Overall Results.}
We find that:
(1) \emph{a review by novelty finds 
no more missed malware than a random review.}
Across the four datasets, it finds 378 missed malware samples,
where a random review of the same size would find 424.6.
On APIGraph, it finds 16 of the 1{,}395 missed malware samples,
and none in 37 of the 48 months.
(2) \emph{a drift alarm does not tell 
when a detector misses more malware.}
Over all 496 pairs of KronoDroid quarters,
the correlation between the MMD of two quarters
and the difference in their false negative rates is $-0.084$.
Over the 31 consecutive quarters, 
the false negative rate rises by more than 10\%,
5$\times$ times without an alarm, 
and an alarm is raised once without a rise.
(3) \emph{TTT corrects about half of the missed malware,
whether it looks novel or not.}
The detector updated by Latent-TTT detects
54.7\% of the low-novelty misses and 49.7\% of the other missed malware.

\begin{figure}[ht]
    \centering
    \begin{subfigure}[t]{\linewidth}
        \centering
        \includegraphics[width=\linewidth]{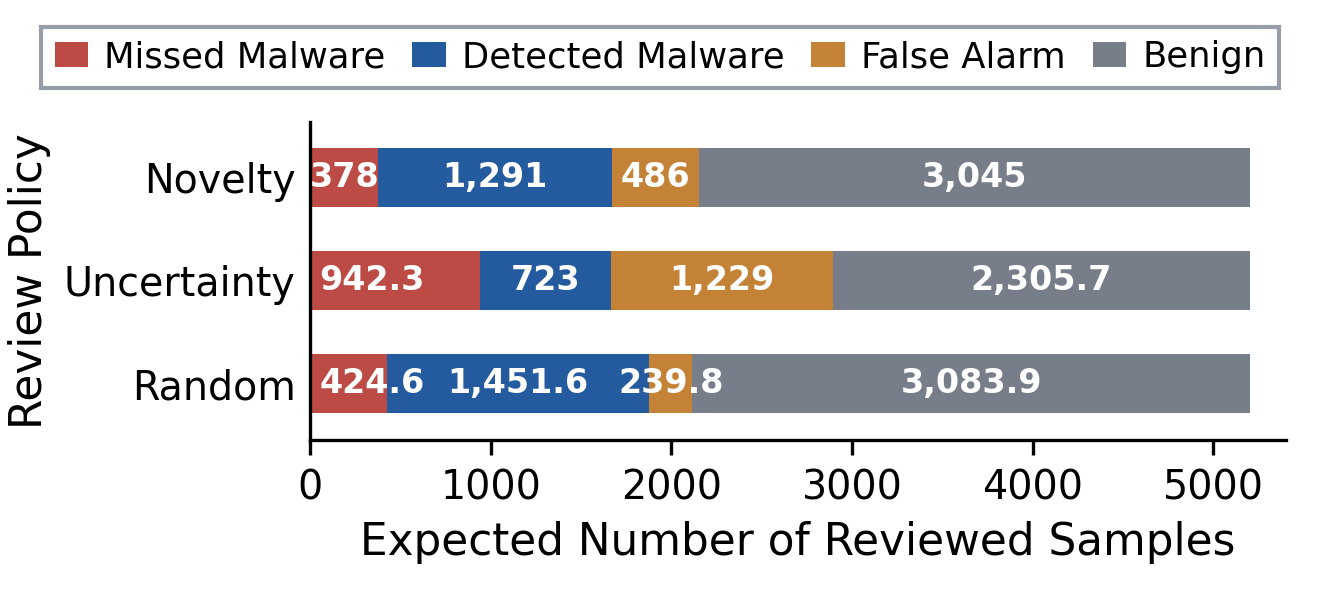}
        \caption{}
    \end{subfigure}\hfill
    \begin{subfigure}[t]{\linewidth}
        \centering
        \includegraphics[width=\linewidth]{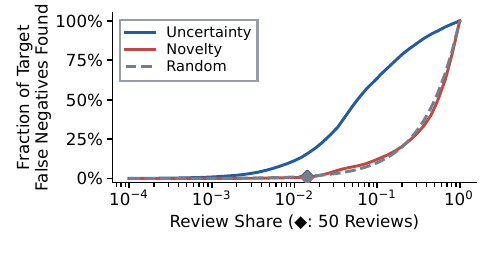}
        \caption{}
    \end{subfigure}
    \caption{\textbf{Review by novelty, by uncertainty, and at random,}
    over the four datasets.
    (a) The samples that a review of 50 per period selects.
    (b) The share of the missed malware that a review finds as its budget grows;
    the diamonds mark a budget of 50.}
    \label{fig:a2-impact}
\end{figure}

\smallskip
\topic{Novelty-Based Review and TTT.}
We also examine why the two do not reach the missed malware.
We find that \emph{what looks new to a detector 
is mostly benign software or malware that it already detects} 
(see Figure~\ref{fig:a2-impact}a).
Of the samples that the review by novelty selects,
67.9\% are benign and 24.8\% are malware that the detector detects,
while a random review would select 63.9\% benign samples.
A larger budget does not help either:
the review by novelty follows the random review at every budget,
while the review by uncertainty stays above both 
(see Figure~\ref{fig:a2-impact}b).
We also find that \emph{an update by TTT adds new misses}.
The updated detector misses 30{,}018 malware samples
that the initial one detects,
and 47.2\% of them are low-novelty misses.
The F1 score of Latent-TTT thus falls below that of the detector
without updates on EMBER2024 and KronoDroid,
as shown in Table~\ref{tab:f1}.

\begin{findingbox}
\label{find:a2-methods}
Techniques relying on novelty do not address the missed malware.
A review of the most novel samples reaches 
mostly benign software and malware 
that the detector already detects,
and a drift alarm does not tell when the detector misses more.
TTT corrects about half of the missed malware,
regardless of novelty, but it adds new misses.
\end{findingbox}

\subsection{Case Studies of Low-Novelty Misses}
\label{subsec:a2-case-studies}

\begin{figure}[t]
    \centering
    \includegraphics[width=0.7\linewidth]{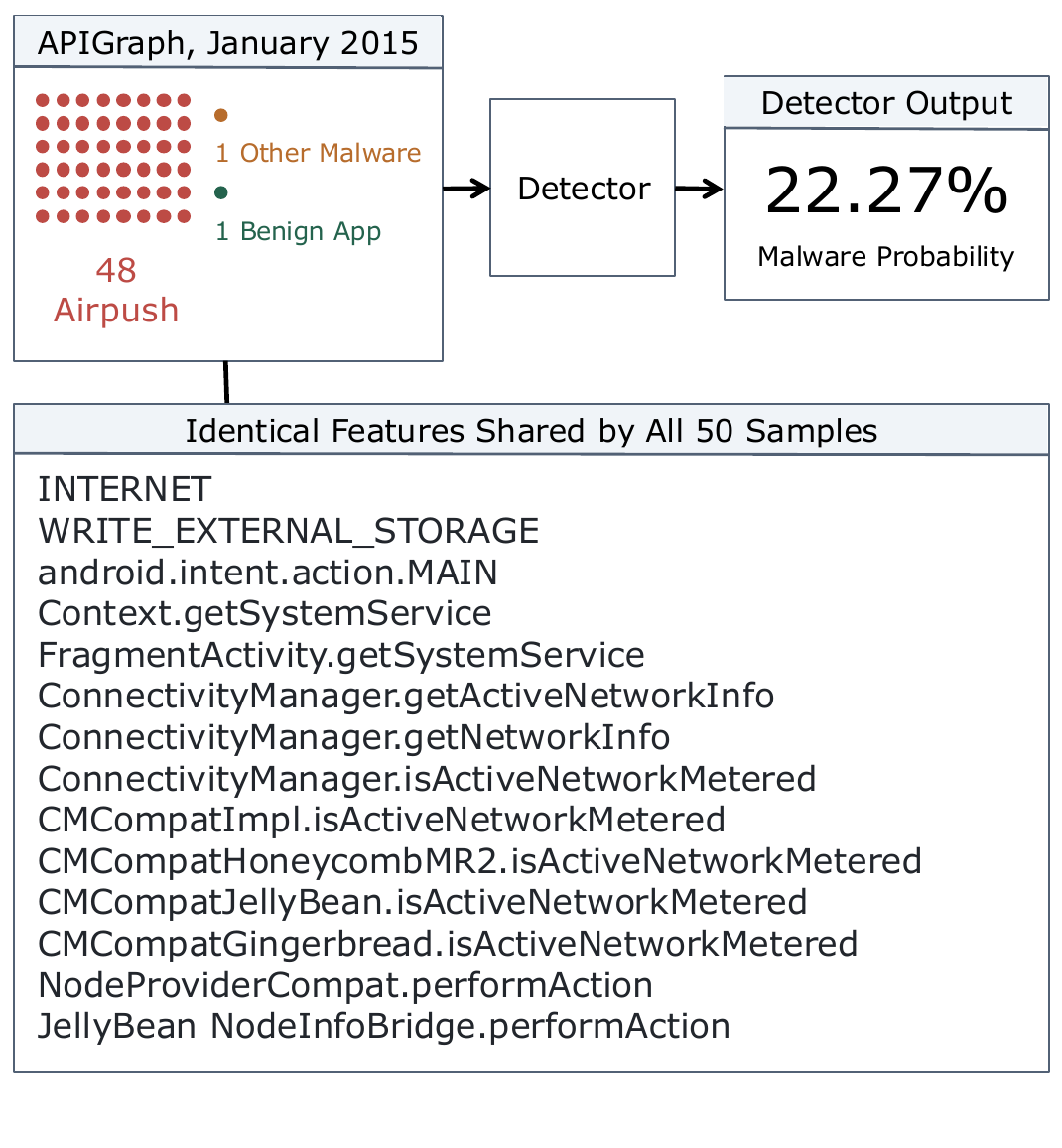}
    \caption{\textbf{Malware with the features of a benign app.} In January 2015, 49 malware samples and one benign app in APIGraph share an identical feature vector, with the 14 active features shown below. The detector uses only this vector and assigns it a malware probability of 22.27\%, predicting benign.
    }
    \label{fig:a2-familiar}
\end{figure}

\noindent
We lastly ask what the low-novelty misses are.
Malware can look like the training data 
when it resembles its benign samples,
or it belongs to one of its malware families.

\smallskip
\topic{Benign-Looking Malware.}
We first examine the malware that resembles the benign training samples.
The extreme case is a \emph{collision}:
a malware sample whose feature vector is identical
to that of a benign training sample.
Figure~\ref{fig:a2-familiar} shows one.
In January 2015, the detector misses 57 malware samples on APIGraph,
and 49 of them have this vector;
48 are the adware Airpush~\cite{fsecure2026airpush}.
Its active features are ordinary ones,
e.g., the permissions for the Internet and the external storage,
and a benign app of the same month has them as well.
\emph{No technique that relies on the features can address such a miss}:
the detector predicts the malware as benign,
and its uncertainty and novelty are those of the benign app.
A label on one sample reveals all 49 misses,
but a detector updated to predict this vector as malware
also raises an alarm on the benign app.
Collisions are rare:
149 malware samples on APIGraph,
of which the detector misses 102 (68.5\%),
i.e., 3.7\% of its low-novelty misses, and none on the other datasets.
Malware close to a collision is more common:
16.4\% of the low-novelty misses on APIGraph 
differ from a benign training sample
in at most five features, against 3.7\% of the detected malware.
We cannot tell whether the features omit the malicious behavior,
the samples are copies with different labels,
or one of the labels is wrong~\cite{zhu2020measuring, wu2023from},
since the released features carry no hashes.
We leave this for future work.

\smallskip
\topic{Known Families.}
We next examine the malware that belongs to the families of the training data.
One such family is FakeInst,
which sends SMS messages to premium-rate numbers~\cite{fsecure2026fakeinst}.
On APIGraph from 2016 to 2018, the detector detects 238 of its 239 samples
with one of two features for reading incoming messages,
\texttt{SMS\_RECEIVED} or \texttt{SmsMessage.getMessageBody},
and misses 89 of the 117 samples with neither.
\emph{Having a family in the training data
does not mean that the detector detects it}.
Over the four datasets,
51.9\% of the low-novelty misses 
belong to a family of the training data.
A detector can also miss more of the same family over time.
On KronoDroid, we compare 
the second and the third quarter of 2016
for the 13 families that appear in both.
The false negative rate rises by 41.05\%:
19.39\% of them come from the same families being missed more often,
and the rest from a larger share of the families 
that the detector misses more.
This is the quarter in which the new variant
of Locker/\allowbreak SLocker appears.

\begin{findingbox}
\label{find:a2-case-studies-findings}
Malware can look like the training data and still be missed. If it has the very features of a benign app, no adaptation technique can address it. If it belongs to a known family, the detector may detect only a part of that family, and less and less of it over time.
\end{findingbox}

\section{Reliability of Adaptation Techniques}
\label{sec:reliability}

\noindent
Our analyses in \S\ref{sec:a1}--\S\ref{sec:a2} show that
the two signals of existing adaptation techniques
do not point to a large part of the missed malware.
We therefore turn to how the \emph{reliability} of 
a detector under drift is measured.
From this measure, a defender can decide 
whether to keep relying on the detector 
and the adaptation technique in use.

\subsection{Limits of Existing Measures}
\label{subsec:challenges}

\noindent
Prior work evaluates the reliability of a detector by
(1) how many errors it makes~\cite{pendlebury2019tesseract, chen2023continuous, alam2025adapt},
or (2) how well its confidence separates them from its correct predictions%
~\cite{geifman2017selective, barbero2022transcending, herzog2025aurora}.
To examine what these measures show about the missed malware, 
we compute them on KronoDroid,
the dataset with the longest deployment 
and the largest differences between the four techniques we evaluate.
For (1), we compute the F1 score of each technique over the 32 quarters,
and count the malware samples that the detector still misses
after every update.
For (2), we use selective classification~\cite{geifman2017selective}:
the initial detector rejects its 50\% least confident predictions,
which should contain its errors.
We then compare the error rate of the predictions that it keeps
with the missed malware among them.

\smallskip
\topic{Results.}
We find that \emph{neither of the two measures shows
the failures that we report in \S\ref{sec:a1}--\S\ref{sec:a2}}.
For (1), the four techniques reach an F1 score of 0.51--0.74.
An F1 score tells how often a technique is wrong, not on which samples.
It thus does not show that the detector misses 
the same 431 malware samples
whichever of the four techniques updates it.
For (2), when the detector rejects its 50\% least confident predictions,
the error rate of the predictions that it keeps is 39.55\% lower,
as most of its errors are among the rejected ones.
By this measure, the confidence separates the errors well.
Yet 29.49\% of the missed malware is 
among the predictions that the detector keeps:
it misses them with high confidence, as in \S\ref{sec:a1}.
The other measures, e.g., calibration, failure prediction, 
and risk estimation, lead to the same finding (Appendix~\ref{appendix:measures}).

\subsection{Our Proposal: Failure Discoverability}
\label{subsec:discoverability}

\noindent
To address these limits, we define the reliability of a detector
as the probability that a defender finds the missed malware
within the review budget.
This definition looks at the malware that the detector misses,
not at how often it is wrong.
It asks in every period if one can discover such malware,
not how well the confidence separates the errors.

\begin{definition}[Failure discoverability]
\label{def:disc}
Let $D_t$ be the samples of period $t$,
and $C_t\!\subseteq\!D_t$ the failures among them, e.g., the missed malware.
Given a budget $m$, a review policy selects $m$ samples $S_t\!\subseteq\!D_t$ for an analyst to label.
The \emph{failure discoverability} of the period is
the probability that the analyst discovers at least one failure:
\[
    \Pr\big[\,S_t \cap C_t \neq \emptyset\,\big].
\]
A detector is \emph{reliable} under the policy with %
$m$ if this probability is $\geq$ 0.95 in every period 
that contains a failure.
\end{definition}

\noindent
To compute this probability, we need three inputs.
The labels of an evaluation give the failures $C_t$.
The technique gives the policy and the budget $m$:
e.g., AL sends the 50 most uncertain samples to the analyst.
If the probability is 1, the analyst is certain to see a failure in that period,
and thus knows that the detector fails.
If it is 0, the analyst sees none,
even when the period contains many failures.
For a random review, the probability is $1 - \binom{N-c}{m} / \binom{N}{m}$
in a period with $N$ samples and $c$ failures, i.e., $m/N$ for a single failure.
Note that we only require the review to find one failure,
as one already tells the defender that the detector is failing.
In \S\ref{sec:a1} and \S\ref{sec:a2},
we already count how many missed malware samples a review finds.
We compute the probability for every period,
because a defender sets $m$ before knowing which periods contain a failure.

\subsection{Discoverability of Persistent Misses}
\label{subsec:our-def-effectiveness}

\noindent
We now apply our definition to the hardest failures:
the malware that the detector still misses
whichever of the four techniques updates it.
We call such a sample a \emph{persistent miss}.
Each technique corrects 45.6--64.0\% of the 8{,}339 malware samples
that the initial detector misses, but 837 of them (10.0\%) are persistent misses,
which the existing measures do not show.
As no technique corrects them,
the only way left is that an analyst finds them in a review.
We thus measure on KronoDroid
how likely a review is to contain a persistent miss.
We leave out the 406 of the first quarter,
in which no technique has updated the detector yet, and use the other 431.
They are in 13 of the 31 later quarters:
two quarters hold 321 of them, and six hold fewer than 10.
We test four reviews:
the most uncertain samples (A1), the most novel ones (A2), random ones,
and samples spread over eight clusters of the feature space (equal-cluster).
For each, we vary the budget from 50 samples per quarter to 400.
When several samples tie at the last position,
we pick among them at random.

\begin{table}[ht]
	\caption{\textbf{Reliability of each review on KronoDroid.}
		 13 quarters contain a persistent miss. 
		 Each cell is the number of these quarters 
		 in which a review of $m$ samples finds 
		 one with a probability of at least 0.95 (Definition~\ref{def:disc}).}
	\label{tab:disc}
	\centering
	\footnotesize
	\setlength{\tabcolsep}{7pt}
	\begin{tabular}{@{}lcccc@{}}
		\toprule
		& \multicolumn{4}{c}{\textbf{Review budget} $m$} \\
		\cmidrule(l){2-5}
		\textbf{Policy} & \textbf{50} & \textbf{100} & \textbf{200} & \textbf{400} \\
		\midrule
		Uncertainty (A1) & 5 & 7 & 12 & 13 \\
		Novelty (A2)     & 8 & 8 & 9  & 12 \\
		Random           & 3 & 5 & 7  & 10 \\
		Equal-cluster    & 3 & 7      & 10      & 11 \\
		\bottomrule
	\end{tabular}
\end{table}

\smallskip
\topic{Results.}
Table~\ref{tab:disc} summarizes our results.
A review finds a persistent miss in a quarter
when it does so with a probability of $\geq$ 0.95.
We find that:
(1) \emph{no review policy is reliable with the budget of 50.}
The review by uncertainty finds 
a persistent miss in 5 of the 13 quarters, the review by novelty in 8, 
and the random and the equal-cluster reviews in 3.
(2) \emph{a review by uncertainty can find none where a random review would.}
In 2014 Q2, 120 of the 1{,}852 samples are persistent misses,
so 50 random samples contain one with a probability of 96.65\%.
Yet none is among the 50 most uncertain samples.
The reason is that 38.1\% of the persistent misses 
are confident misses, against 24.7\% of all missed malware.
The random and the equal-cluster reviews, 
in contrast, have a chance in every quarter.
(3) \emph{to be reliable, a review needs at least the budget of 400.}
The review by uncertainty finds
	a persistent miss in all 13 with the budget of 400.
With the same budget, the review by novelty
	finds one in 12, and the random review in 10.
The equal-cluster review needs 571 samples to be reliable.

\begin{findingbox}
\label{find:persistent}
With a review budget of 50--200 samples per period,
no review finds the malware that stays missed in every period.
The review by uncertainty does so with 400.
\end{findingbox}

\subsection{DASS: An Instrumentation Tool}
\label{subsec:case-study}

\noindent
In \S\ref{subsec:our-def-effectiveness},
we see that a review policy that uses one signal
is not reliable with a budget of 50--200 samples.
Yet a defender does not have to rely on one signal.
They can look at multiple signals, which may complement each other,
and decide in each period which adaptation technique to run,
and thus whether to ask an analyst for labels~\cite{bakirov2021automated}.
We test if such a defender finds the persistent misses.
To do so, we build \ourmethod{} (Drift-Aware Strategy Selection),
an instrumentation tool that makes this decision 
from multiple signals in every period, as the defender would.
In each period, \ourmethod{} computes the two signals 
from the incoming samples and selects the adaptation technique to apply. 
It selects among the existing techniques 
and applies them without any modification. 
Due to the space limit, we show the whole procedure
in Algorithm~\ref{alg:dass} in Appendix~\ref{appendix:dass}.

\smallskip
\topic{Signals and Selection Rules.}
\ourmethod{} uses two signals.
For the uncertainty (A1), it takes the mean entropy
of the detector's predictions on the incoming samples.
For the novelty (A2), it takes the MMD
between the incoming samples and the training data~\cite{gretton2012mmd}.
We also test other signals,
but they do not lead to better selections 
(see Appendix~\ref{appendix:dass}).
\ourmethod{} then assigns each signal one of three levels
by two thresholds (see Configuration below).
A signal is low below the lower threshold,
extreme above the upper one, and high if it sits in between.

\begin{table}[ht]
	\caption{\textbf{\ourmethod{} selection rules.}
		Each row gives the levels of the two signals in a period,
		the technique that \ourmethod{} selects,
		and the review budget of each technique.}
	\label{tab:dass-rules}
	\centering
	\footnotesize
	\setlength{\tabcolsep}{5pt}
	\begin{tabular}{@{}lllr@{}}
		\toprule
		\textbf{Entropy (A1)} & \textbf{MMD (A2)} & \textbf{Selected technique} & \textbf{Review budget} \\
		\midrule
		low or high & low  & ADAPT          & 0  \\
		low         & high & Latent-TTT     & 0  \\
		high        & high & AL-uncertainty & 50 \\
		\multicolumn{2}{@{}l}{either one is extreme} & AL-uncertainty & 50 \\
		\bottomrule
	\end{tabular}
\end{table}

Based on the levels of the two signals,
\ourmethod{} selects one of three techniques:
ADAPT, Latent-TTT, or AL-uncertainty.
Table~\ref{tab:dass-rules} shows our selection rules.
When the MMD is low, the incoming samples look like the training data.
The confident predictions of the detector are then likely to be correct,
so \ourmethod{} selects ADAPT, which uses them as pseudo-labels.
When the MMD is high and the entropy is low,
the incoming samples have changed,
but the detector remains confident.
Its confident predictions are then less reliable,
so \ourmethod{} selects Latent-TTT,
which adapts the detector to the new samples and not to its predictions.
If both signals are high,
the incoming samples have changed,
and the detector is uncertain about them.
When a signal is extreme,
\ourmethod{} has not seen such a value before.
In both cases, a technique without labels has little to rely on,
so \ourmethod{} selects AL and asks an analyst to label 50 samples.

\smallskip
\topic{Configuration.}
We define the \ourmethod{} selection rules 
and thresholds as a defender would.
We group the quarters of KronoDroid by the levels of the two signals,
and take for each group the technique that improves the F1 score the most
(Table~\ref{tab:regimes} in Appendix~\ref{appendix:dass}).
We set the thresholds from the training data 
and the first two periods of each dataset,
so that they need no data of a later period.
The lower threshold of the MMD is 
the 90th percentile of its values on these data,
and that of the mean entropy is the 20th percentile.
The upper threshold of a signal is its largest value on them.
We use the same rules and the same percentiles on all four datasets.

\subsection{DASS Reliability}
\label{subsec:dass-eval}

\begin{table}[t]
    \caption{\textbf{Performance of \ourmethod{}.}
    We compare the F1 score with three selections.
    \emph{Random} selects one of the three techniques uniformly in each period,
    \emph{Best} is the single technique with the highest F1 score over the deployment,
    and \emph{Oracle} selects the best technique of each period.
    \emph{Labels} is the number of samples that an analyst labels
    over the deployment, with \ourmethod{} and with AL.}
    \label{tab:dass-f1}
    \centering
    \footnotesize
    \setlength{\tabcolsep}{3.2pt}
    \begin{tabular}{@{}lccccrr@{}}
        \toprule
        & \multicolumn{4}{c}{\textbf{F1 score}} & \multicolumn{2}{c}{\textbf{Labels}} \\
        \cmidrule(lr){2-5}\cmidrule(l){6-7}
        \textbf{Dataset} & \textbf{\ourmethod{}} & \textbf{Random} & \textbf{Best} & \textbf{Oracle}
        & \textbf{\ourmethod{}} & \textbf{AL} \\
        \midrule
        BODMAS     & 0.97 & 0.97 & 0.97 & 0.97 & 400       & 550 \\
        EMBER2024  & 0.96 & 0.93 & 0.96 & 0.96 & 200       & 550 \\
        APIGraph   & 0.90 & 0.87 & 0.90 & 0.90 & 2{,}050 & 2{,}350 \\
        KronoDroid & 0.71 & 0.64 & 0.74 & 0.79 & 800     & 1{,}550 \\
        \bottomrule
    \end{tabular}
\end{table}

\noindent
We run \ourmethod{} on the four datasets and evaluate it in three ways.
First, we compute its F1 score, the measure of prior work (\S\ref{subsec:challenges}),
to see how a defender who follows both signals looks by this measure.
\ourmethod{} has no detector of its own.
In each period, its predictions are those of the technique that it selects,
so its F1 score in the period is the F1 score of that technique.
We compare it with the best of the three techniques, a random selection among them,
and the Oracle, which selects the best technique of each period.
Second, we count the periods in which \ourmethod{} selects
the best and the worst of the three techniques.
The F1 score summarizes the whole deployment,
so it does not show whether the two signals point to the right technique in each period.
The first two measures tell how well \ourmethod{} detects malware,
but not whether the defender finds the malware that stays missed.
Third, we thus compute the failure discoverability of this malware.
In the periods in which AL is not selected,
no sample is reviewed, and the discoverability is zero.
On KronoDroid, we compute it for the 431 persistent misses
of \S\ref{subsec:our-def-effectiveness}.
On the other three, we compute it for the \emph{shared misses},
i.e., the malware that the initial detector and the three techniques all miss.

\smallskip
\topic{Results.}
We find that:
(1) \emph{by its F1 score, \ourmethod{} looks as good as the techniques.}
In Table~\ref{tab:dass-f1}, it reaches the F1 score of the best technique
on BODMAS (0.97), EMBER2024 (0.96), and APIGraph (0.90).
On KronoDroid, it reaches 0.71, close to the best technique (0.74)
and above a random selection (0.64).
(2) \emph{it avoids the worst technique,
but on KronoDroid it does not find the best one.}
On BODMAS, EMBER2024, and APIGraph, it selects the best technique
in 50.0--65.2\% of the periods and the worst in 0.0--10.0\%
(see Figure~\ref{fig:selection} in Appendix~\ref{appendix:dass}).
On KronoDroid, it selects the worst technique in 16.7\% of the quarters,
but the best one in only 20.0\%,
less often than a random selection among the three techniques would.
(3) \emph{it does not find the malware that stays missed.}
The shared misses, which no selection can correct,
are 11.0\% of the missed malware on KronoDroid,
and 47.1\%, 38.3\%, and 82.6\% on BODMAS, EMBER2024, and APIGraph.
A review is thus the only way to find them.
Yet of the 13 quarters of KronoDroid with a persistent miss,
\ourmethod{} selects AL in only 9.
Neither signal tells in which quarters the detector misses more malware:
the correlation with the false negative rate
is $-0.084$ for the MMD and $+0.023$ for the mean entropy.
Over the 13 quarters, the review finds a persistent miss
with a probability of 24.35\% on average.
If \ourmethod{} always selected AL, this would be 38.76\%.
On BODMAS, EMBER2024, and APIGraph, the review finds a shared miss
with a probability of 36.36\%, 18.18\%, and 51.06\% on average.

\smallskip
\topic{Impact of Configurations.}
Our results may depend on how we configure \ourmethod{}.
We thus test the choices that a defender makes:
we derive the rules from the first half of KronoDroid alone,
vary the thresholds over 81 combinations,
set them anew in every period,
and replace the signals.
Our findings remain the same.
The F1 score of \ourmethod{} stays similar,
and no configuration of the thresholds or the signals
finds a persistent miss with a probability above a third on average.
We report the details in Appendix~\ref{appendix:dass}.

\begin{figure}[ht]
	\centering
	\includegraphics[width=\linewidth]{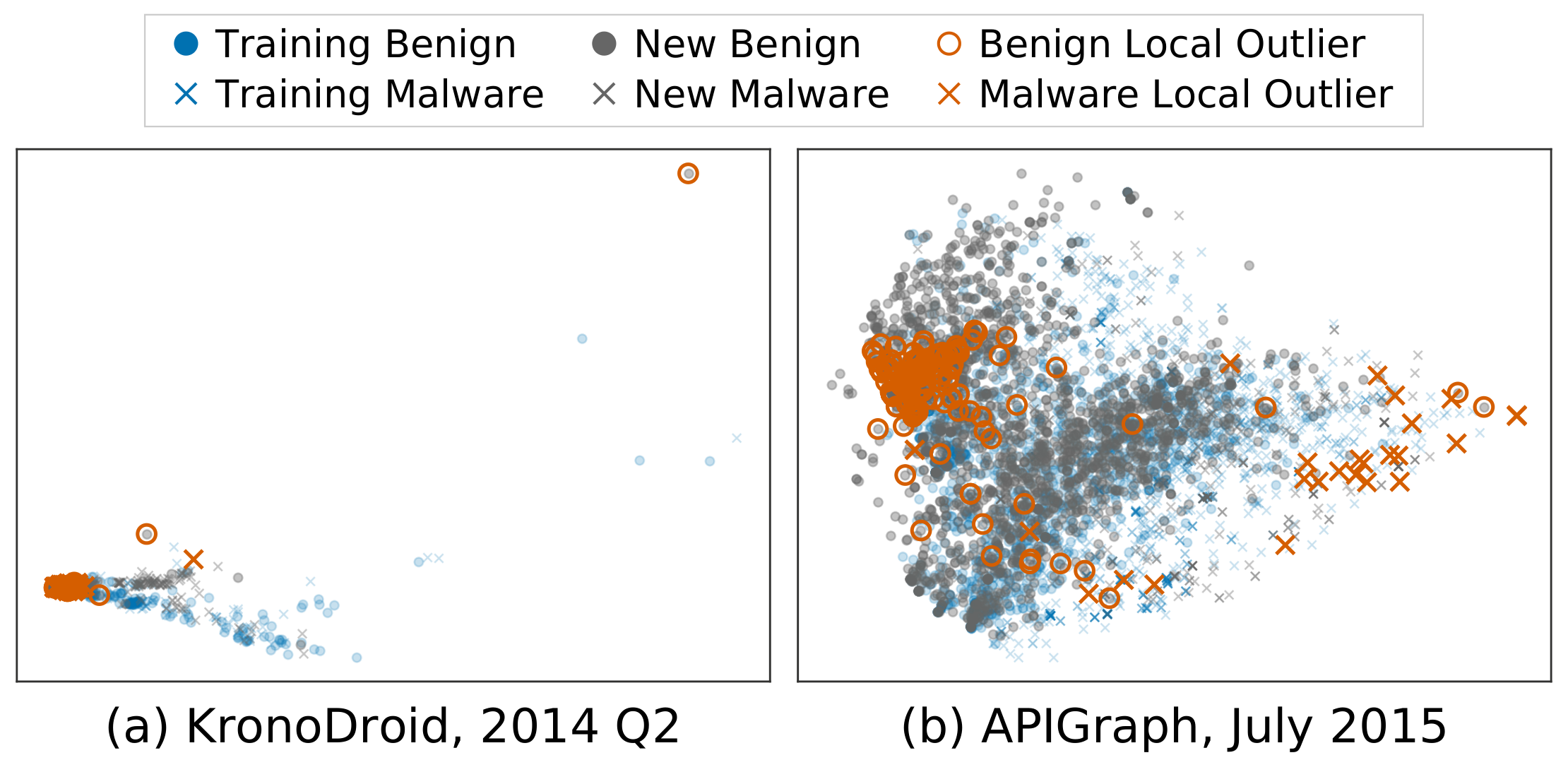}
	\caption{\textbf{Two periods in which \ourmethod{} fails.}
		We project samples of (a) KronoDroid in 2014 Q2 
		and (b) APIGraph in 2015.07 onto two dimensions using PCA.
		Blue marks the training data, gray the incoming samples, and orange the local outliers.}
	\label{fig:dass-cases}
\end{figure}

\smallskip
\label{subsec:dass-failures}%
\topic{Failure Modes.}
We analyze how \ourmethod{} fails to find the missed malware
and identify two failure modes, one for each signal.
Figure~\ref{fig:dass-cases} shows a period of each.
We project the training data and the incoming samples of the period 
onto two dimensions with principal component analysis (PCA),
and mark the local outliers~\cite{breunig2000lof}.
\begin{enumerate}[label=(\arabic*), topsep=0.1em, itemsep=0.1em, leftmargin=1.4em, labelsep=0.25em]
    \item \textbf{The analyst labels the wrong samples (A1).}
    In 2014 Q2 on KronoDroid, the detector misses 949 of the 1{,}745 malware samples,
    and 120 of them are persistent misses.
    A defender needs a review the most in such a quarter.
    \ourmethod{} does ask for one.
    The incoming samples stay close to the training data (Figure~\ref{fig:dass-cases}a),
    but the entropy alone makes it select AL.
    Yet the detector is not uncertain about what it gets wrong.
    It is wrong on 52.3\% of the samples of the quarter,
    but on only 26.0\% of the 50 samples that the analyst labels,
    and none of them is a persistent miss.
    This is the failure of A1 in \S\ref{sec:a1}:
    asking for labels in the right quarter is not enough
    when they go to the uncertain samples.
    In this quarter, 50 random samples contain a persistent miss
    with a probability of 96.65\%.
    \item \textbf{The analyst labels no sample (A2).}
    In 2015.07 on APIGraph, nothing looks wrong.
    The detector reaches an F1 score of 0.92,
    and the incoming samples overlap the training data (Figure~\ref{fig:dass-cases}b).
    The MMD is thus low, so \ourmethod{} 
    selects ADAPT and asks for no label.
    Yet the detector misses 16 malware samples in this month, 
    15 of them with high confidence,
    and 12 stay missed after each of the three techniques.
    This implies malware that looks like the training data can still be missed.
    A defender who asks for labels only when 
    a signal is high never learns about such malware.
\end{enumerate}

\begin{findingbox}
\label{find:dass-failures}
Using both signals does not necessarily
help a defender find the persistent misses.
While the F1 score looks as good as that of the best technique,
the signals guide the analyst to the wrong samples, or to none.
\end{findingbox}

\section{Discussion}
\label{sec:discussion}

\noindent
Here we discuss how to make 
the adaptation techniques we evaluate 
(AL, pseudo-labeling, and TTT) more reliable. 
We present a simple mitigation for each and evaluate them on KronoDroid,
the dataset with the longest deployment 
and the largest differences in performance across the techniques. 
We also discuss what remains open for each technique.

\smallskip
\topic{Active Learning.}
In our evaluation, AL asks an analyst to label
the 50 most uncertain samples of a period.
This review reliably finds a persistent miss
in only 5 of the 13 deployment periods.
As a mitigation, we split the budget.
The analyst labels the 25 most uncertain samples
and 25 samples spread over clusters of the feature space.
\emph{We find that the split does not make the review reliable in more periods,
but raises the chance of finding a persistent miss at the same cost.}
The 50 labeled samples of a period contain
a persistent miss with a probability of 61.8\% on average,
compared to 46.5\% without the split.
The lowest probability over the periods 
also increases, from zero to 5.5\%.
The F1 score of the detector 
increases slightly, from 0.737 to 0.742.
We leave for future work 
how to combine the two selections optimally,
e.g., how to divide the budget.

\smallskip
\topic{Pseudo-Labeling.}
ADAPT fine-tunes the detector
on its confident predictions, the pseudo-labels.
Our results show that it assigns a benign pseudo-label
to 74.3\% of the confident misses.
As a mitigation, we audit the pseudo-labels before each update.
An analyst labels 20 of them at random,
and we skip the update if at least 8 are wrong.
For instance, the audit skips the update of 2016 Q3,
in which 79.5\% of the pseudo-labels are wrong.
\emph{We find that the audit does not reduce the missed malware.}
The detector misses slightly more malware with the audit (22.2\%)
than without it (21.7\%).
This holds for every threshold from 2 to 18.
The reason is that skipping an update
also discards the correct pseudo-labels of its period.
We leave for future work
how to make such an audit effective,
e.g., how to remove only the wrong pseudo-labels.

\smallskip
\topic{Test-Time Training.}
Latent-TTT updates the detector
on the incoming samples without labels.
In our evaluation, the updated detector
has a lower F1 score than the initial one in 15 of the 31 periods.
As a mitigation, we check each update on the training data,
for which a defender already has labels.
We skip the update if the updated detector
detects less of the training malware than the initial one.
\emph{We find that this check prevents most of the updates
that lower the F1 score, without any new label.}
It skips the update in 10 of these 15 periods,
and in none of the others.
Using this approach, the F1 score of Latent-TTT
increases from 0.50 to 0.69 on average,
and exceeds that of the initial detector (0.62).
However, this check does not make Latent-TTT more reliable by our definition.
A missed malware sample is discovered only when an analyst reviews it,
and Latent-TTT involves no review, regardless of the check.
It also covers only the malware in the training data.
We leave for future work
how to extend it to malware not in the training data,
e.g., a new variant of a known family.

 \section{Conclusion}
\label{sec:conclusion}

In this work, we ask why malware remains missed
after concept drift adaptation.
We show that it does so because existing techniques rely on
the uncertainty of a detector and the novelty of the incoming samples,
and a large fraction of the missed malware has neither.
Our case studies trace this malware to the data,
e.g., to families that evolve
and to malware with exactly the features of a benign app.
We also propose \emph{failure discoverability},
a measure of whether an analyst can find the missed malware in a review,
which complements the detection performance.
To show why both are needed, we build \ourmethod{},
a test instrument that selects among the techniques by both signals.
\ourmethod{} reaches an F1 score close to that of the best technique,
but on KronoDroid, the samples it sends to an analyst
contain the missed malware with a probability of about one in four.
Our discussion shows that spreading a part of the review budget
over the feature space raises this probability,
and that checking an update against the training labels
prevents most of the updates that lower the F1 score.
We hope that our findings encourage future work
on signals beyond the two, and
on techniques that make the missed malware easier to find
and are thus more reliable.

\bibliographystyle{IEEEtran}
\bibliography{bib/thiswork}

\section*{Ethics Considerations}
\label{sec:ethics}

\noindent
We do \emph{not} collect, execute, or distribute malware.
Our work uses four malware datasets that are publicly available
and widely used in the community,
along with the predictions of detectors trained on them.
Our findings describe blind spots that an attacker could use,
e.g., malware that a detector confidently predicts as benign
is not selected for review.
We consider the benefit of reporting them to defenders greater than the risk,
as the samples already exist in public datasets
and we do not construct or release a new attack.

\section*{Acknowledgments}
\label{sec:ai-ack}

\noindent
Eunjin Roh and Sanghyun Hong are in part 
supported by the Google Faculty Research Award (2023). 
Yigitcan Kaya, during his postdoc at UC Santa Barbara, was supported by an appointment to the Intelligence Community Postdoctoral Research Fellowship Program at the National Institute of Standards and Technology administered by Oak Ridge Institute for Science and Education (ORISE) through an interagency agreement between the U.S. Department of Energy and the Office of the Director of National Intelligence (ODNI).
The findings and conclusions in this work 
are those of the author(s) and do not necessarily represent 
the views of the funding agency.

\smallskip
\topic{AI-use statement.}
We used large language models
(Anthropic Claude and OpenAI ChatGPT) as writing assistants in this paper.
We decided the structure, the claims, and the content of each section,
and the models helped turn our notes and comments into text and revise it.
We reviewed and revised the text and take full responsibility for its content.
The models also helped revise and debug the code of our experiments
and the scripts that aggregate our results.
They did not design or run the experiments,
and we verified the numbers and claims against our results.

\appendices
\raggedbottom
\setcounter{topnumber}{4}\setcounter{bottomnumber}{3}\setcounter{totalnumber}{6}\setcounter{dbltopnumber}{3}
\renewcommand{\topfraction}{0.95}\renewcommand{\bottomfraction}{0.8}\renewcommand{\textfraction}{0.05}
\renewcommand{\floatpagefraction}{0.7}\renewcommand{\dbltopfraction}{0.95}\renewcommand{\dblfloatpagefraction}{0.7}
\section{Data Availability}
\label{sec:data-availability}

The four datasets are public and available from the original studies%
~\cite{zhang2020enhancing, yang2021bodmas, joyce2025ember2024, guerra2021kronodroid}.
We do not redistribute them, and we do not share malware samples.
We will release the code of our measurements
(review depth, novelty score, tracking of misses, and failure discoverability),
the per-sample predictions of the five detectors on each deployment period,
and the implementation of \ourmethod{},
under an open-source license at
\href{https://github.com/Trustworthy-and-Responsible-AI-Lab/concept-drift-blind-spots}{this public repository}.

\section{Properties of the Metrics}
\label{appendix:metrics}

We provide the properties of review depth and the novelty score used in
\S\ref{subsec:measuring-a1} and \S\ref{subsec:measuring-a2},
and describe how we compute them.

\begin{figure*}[!t]
  \centering
    \begin{subfigure}[t]{0.49\textwidth}
    \centering
    \includegraphics[width=\linewidth]{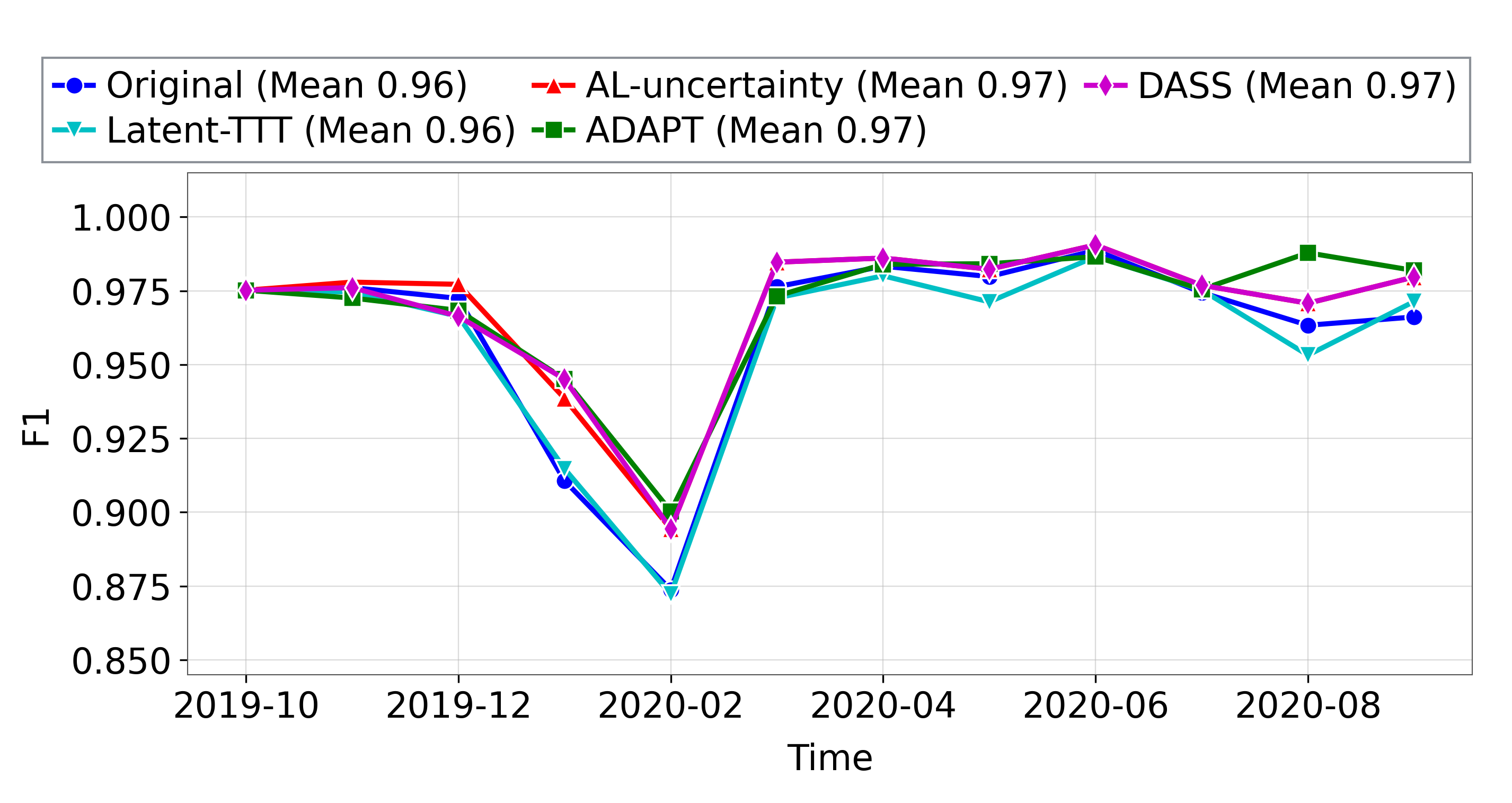}
    \caption{BODMAS}
  \end{subfigure}\hfill
  \begin{subfigure}[t]{0.49\textwidth}
    \centering
    \includegraphics[width=\linewidth]{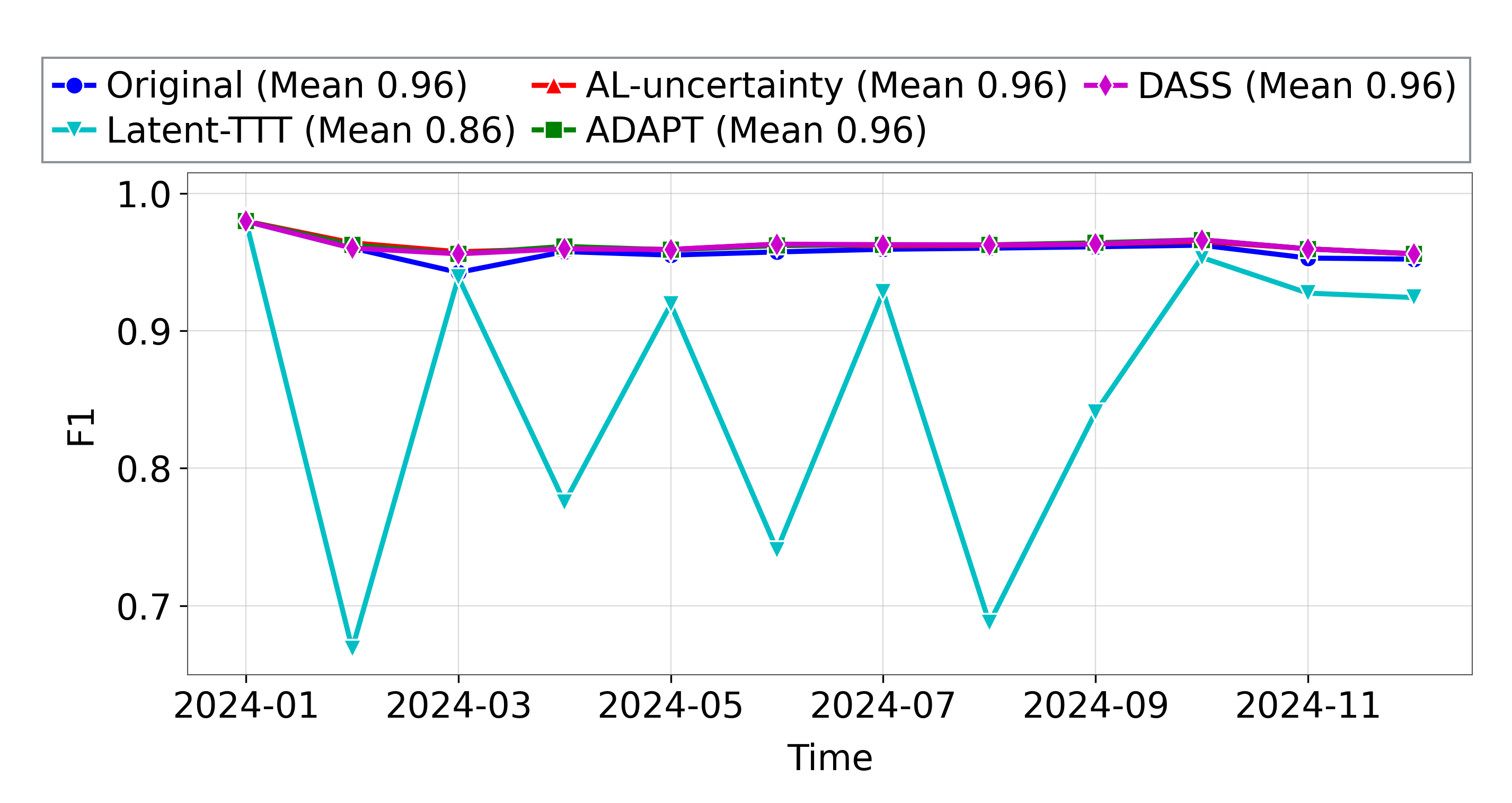}
    \caption{EMBER2024}
  \end{subfigure}

  \vspace{0.6em}

  \begin{subfigure}[t]{0.49\textwidth}
    \centering
    \includegraphics[width=\linewidth]{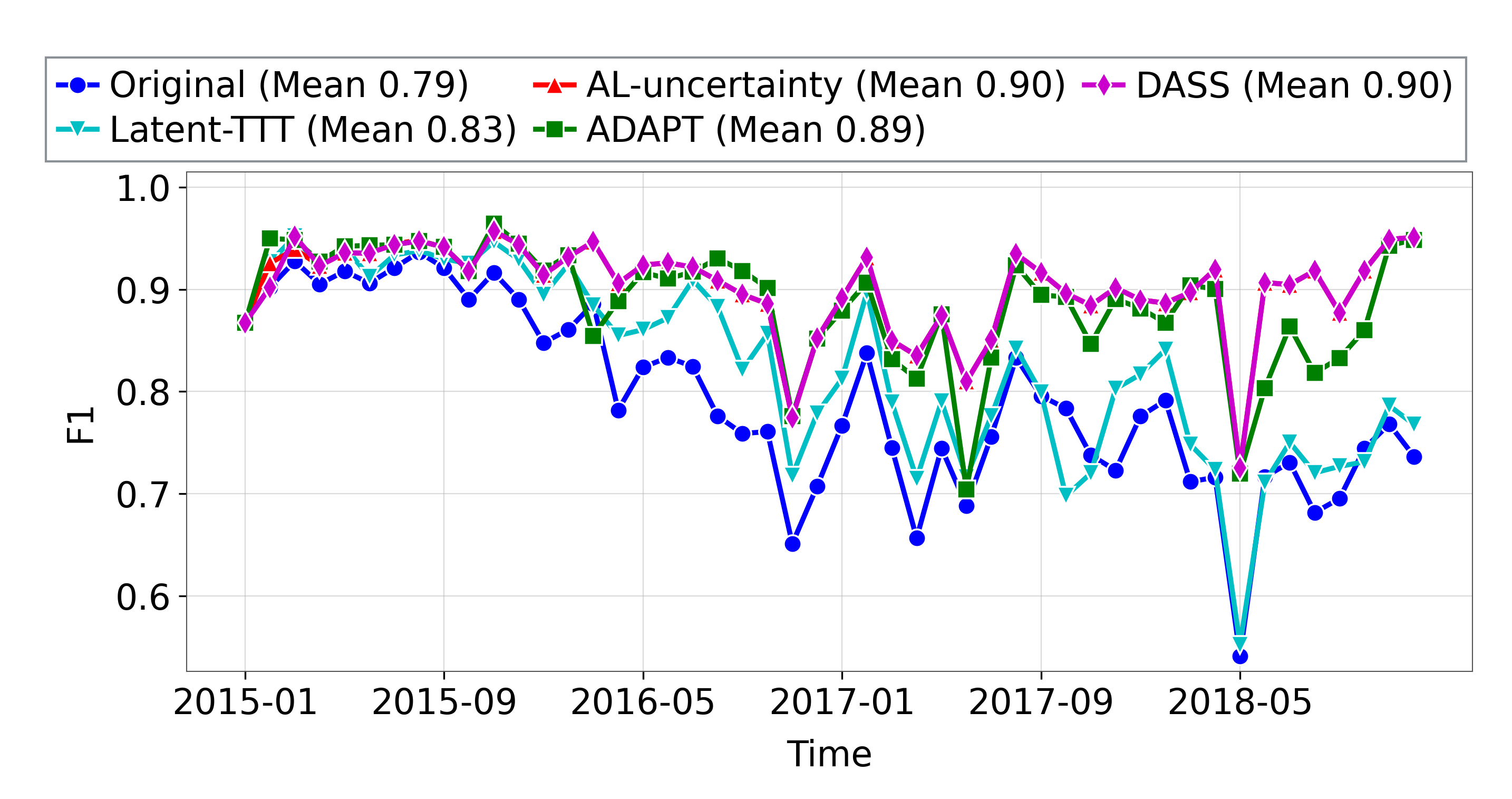}
    \caption{APIGraph}
  \end{subfigure}\hfill
  \begin{subfigure}[t]{0.49\textwidth}
    \centering
    \includegraphics[width=\linewidth]{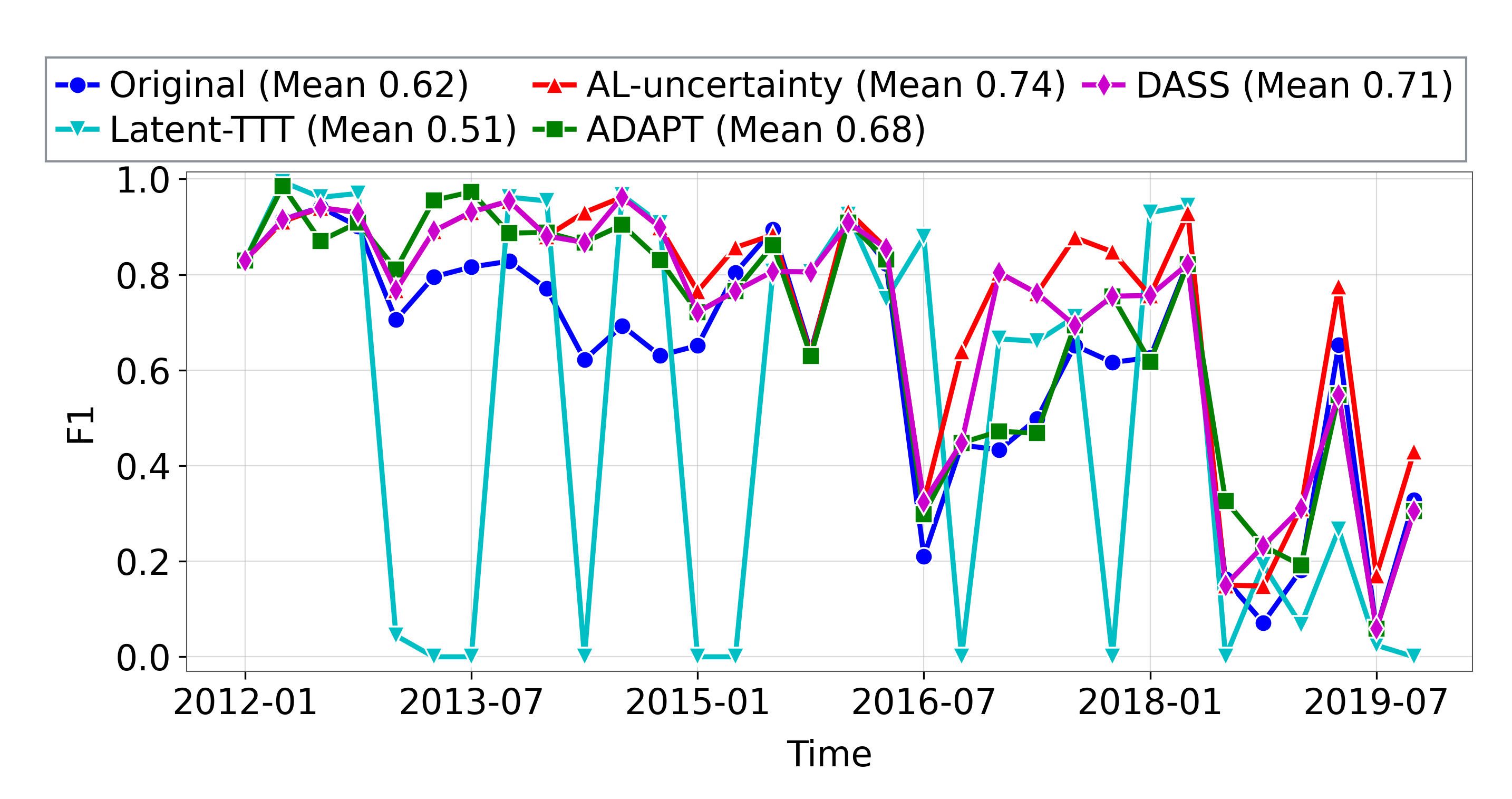}
    \caption{KronoDroid}
  \end{subfigure}

  \caption{\textbf{F1 scores over the deployment periods.}
  \emph{Original} is the initial detector without updates,
  and \emph{DASS} selects a technique in each period.}
  \label{fig:f1-time}
\end{figure*}

\smallskip
\topic{Review Depth.}
For target samples $M$ and reference samples $R$, review depth $\depth_s(M; R)$ is the fraction of target--reference pairs in which the reference sample has a higher score $s$, counting each tie as half.
Definition~\ref{def:depth} takes $M = M_t$ and $R = D_t \setminus M_t$.
The metric depends only on the score ordering and treats ties explicitly.

\begin{proposition}[Depth and AUROC]
\label{prop:auroc}
Let $\mathrm{AUROC}_s(M, R)$ be the area under the ROC curve
of $s$ as a detector of $M$ against $R$.
Then $\depth_s(M; R) = 1 - \mathrm{AUROC}_s(M, R)$.
\end{proposition}

\noindent\emph{Proof.}
For $x$ drawn uniformly from $M$ and $x'$ from $R$,
the AUROC equals $\Pr[s(x) > s(x')] + \tfrac{1}{2}\Pr[s(x) = s(x')]$~\cite{hanley1982meaning}.
By Def.~\ref{def:depth}, the depth equals
$\Pr[s(x') > s(x)] + \tfrac{1}{2}\Pr[s(x') = s(x)]$.
The three probabilities of $>$, $<$, and $=$ sum to one,
so the two quantities sum to one. \hfill$\square$

\begin{proposition}[Aggregate depth is a mixture]
\label{prop:mixture}
Partition the errors into missed malware $M$ and false alarms $F$,
and the correct predictions into detected malware $C_1$ and correct benign $C_0$.
Let $E = M \cup F$ and $C = C_1 \cup C_0$.
Then
\[
    \depth_s(E; C) = \!\!\sum_{A \in \{M, F\}} \sum_{B \in \{C_1, C_0\}}\!\!
    \tfrac{|A|}{|E|}\, \tfrac{|B|}{|C|}\, \depth_s(A; B).
\]
\end{proposition}

\noindent\emph{Proof.}
The position against $C$ is the average of the positions against $C_1$ and $C_0$,
weighted by their sizes,
and the mean over $E$ is the average of the means over $M$ and $F$, weighted by theirs. \hfill$\square$

\smallskip
The aggregate depth can therefore change with the malware share
even when the depth for each error type against each correct class stays fixed.

\smallskip
\topic{Uncertainty and Reference Sets.}
We set the score to the entropy of the predicted malware probability,
\[
    u(x) = -p(x)\log p(x) - (1 - p(x))\log(1 - p(x)),
\]
and write $\dunc$ for the review depth of missed malware $M_t$ (Eq.~\ref{eq:missed}) under this score.
For binary predictions, entropy, least confidence, and margin give the same ordering when ranked from most to least uncertain~\cite{settles2009active}.
We compare missed malware with the rest of the pool, with detected malware, and with benign samples.
The first comparison represents what the analyst sees in the pool,
and the second shows how uncertainty ranks misses relative to malware the detector catches.
With the rest of the pool as the reference, we count A1 as holding in a period when $\dunc < 0.5$.
We also compare false alarms with correctly classified benign samples using the same score, $\depth_u(F; C_0)$.

\smallskip
\topic{Aggregation.}
We average review depth across periods, weighting each period by its number of misses,
\[
    \bar{\depth} = \frac{\sum_t |M_t|\,\depth(M_t; R_t)}{\sum_t |M_t|},
\]
where $R_t$ is the reference set for period $t$ and the numerator sums over periods with at least one miss.
We also count the periods with a depth below 0.5.

\smallskip
\topic{Novelty Score.}
A past-versus-current classifier learns to distinguish samples from the initial reference set and the current pool.
Such classifiers have been used to detect and characterize distribution shift~\cite{lopezpaz2017c2st, rabanser2019failing}.
We use the classifier's score for each sample to rank the current pool.

\begin{proposition}[Novelty is a density ratio]
\label{prop:novelty}
Let $q_0$ and $q_t$ be the densities of past and current features, and let $\pi \in (0,1)$ be the prior probability of the current class.
The Bayes-optimal probability that $x$ comes from the current pool is
\[
    g_t^*(x) = \frac{\pi\, q_t(x)}{\pi\, q_t(x) + (1 - \pi)\, q_0(x)},
\]
which is increasing in the ratio $q_t(x) / q_0(x)$ wherever $q_0(x)>0$.
If $q_t = q_0$, then $g_t^* \equiv \pi$ on their support, and the depth of every target under $g_t^*$ is 0.5.
\end{proposition}

\noindent\emph{Proof.}
The first claim is Bayes' rule applied to the past-or-current label of a sample.
Where $q_0(x)>0$, dividing by $q_0(x)$ gives $g_t^* = \pi r / (\pi r + 1 - \pi)$ with $r = q_t / q_0$, which increases in $r$.
If $q_t = q_0$, all samples tie, and every tie contributes $\tfrac{1}{2}$ to the depth. \hfill$\square$

\smallskip
\topic{Distance-Based Scores.}
Distance-based methods score a sample by how far it lies from reference samples or class representatives in a chosen feature space~\cite{yang2021cade}.
Two samples that lie close in that space can differ in behavior~\cite{pierazzi2020intriguing}.
Appendix~\ref{appendix:knn} compares the ranking from our past-versus-current classifier with rankings based on distances to the nearest training samples.

\smallskip
\topic{Out-of-Fold Scoring and Validation.}
We divide the past and current samples into five folds and place identical feature vectors in the same fold.
Each sample is scored by a classifier trained on the other four folds,
which contain neither that sample nor an identical feature vector.
We use the same classifier and hyperparameters across datasets and periods
(Appendix~\ref{appendix:discriminator}).

As a no-shift check, we train the classifier to distinguish two subsets of the same past data.
When the feature distributions are equal, Proposition~\ref{prop:novelty} gives 0.5 as the benchmark for both AUC and review depth.
We report the measured AUCs in \S\ref{subsec:a2-novelty} and describe the procedure in Appendix~\ref{appendix:discriminator}.

\smallskip
\topic{Missed Malware and Exact Feature Matches.}
We report $\dnov$ for all missed malware $M_t$.
We also count the malware in $D_t$ whose feature vector is identical to that of a benign sample in the past data.
We also report the detector's false negative rate on held-out past data as a reference for how often it missed malware before deployment.

\begin{proposition}[Changes without a footprint]
\label{prop:footprint}
Let $s$ be a label-free score that depends only on a sample's feature vector,
the feature vectors in the pool, and the detector.
\begin{enumerate}
    \item Under the same pool and detector, two samples with identical feature vectors receive the same score and contribute $\tfrac{1}{2}$ to depth when compared.
    \item With the feature pool and detector fixed, changing the labels alone can change $M_t$ and the false negative rate while leaving scores and statistics computed from those inputs unchanged.
\end{enumerate}
\end{proposition}

\noindent\emph{Proof.}
Identical feature vectors give the score the same inputs.
Changing the labels leaves the score inputs fixed and can change which predictions count as false negatives. \hfill$\square$

\noindent
Proposition~\ref{prop:footprint} shows why a score based only on features and a fixed detector cannot guarantee A2.
This is consistent with the broader result that accuracy under shift cannot be identified from unlabeled data without assumptions on the shift~\cite{garg2022leveraging}.
We measure where missed malware ranks in \S\ref{subsec:a2-novelty}
and examine exact feature matches in \S\ref{subsec:a2-case-studies}.

\begin{figure*}[!t]
    \centering
    \begin{subfigure}[t]{0.32\linewidth}
        \centering
        \includegraphics[width=\linewidth]{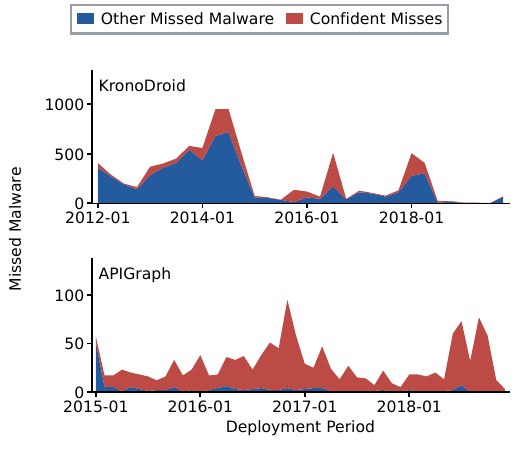}
        \caption{}
    \end{subfigure}
    \begin{subfigure}[t]{0.32\linewidth}
        \centering
        \includegraphics[width=\linewidth]{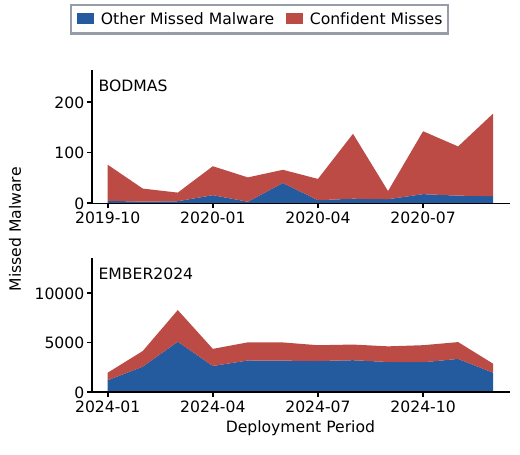}
        \caption{}
    \end{subfigure}
    \begin{subfigure}[t]{0.32\linewidth}
        \centering
        \includegraphics[width=\linewidth]{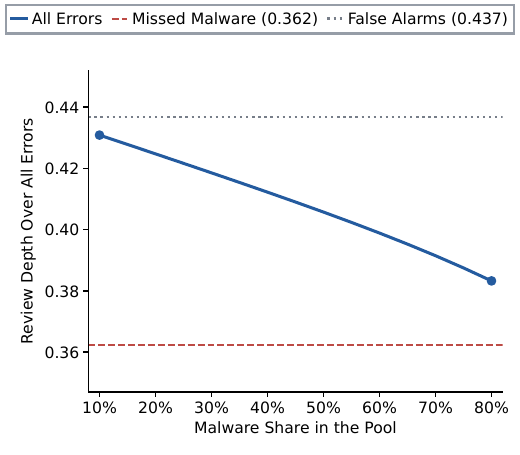}
        \caption{}
    \end{subfigure}
    \caption{\textbf{Confident misses over time and aggregate review depth.} (a) Counts of confident misses and other missed malware by deployment period on KronoDroid and APIGraph. (b) The corresponding counts on BODMAS and EMBER2024. (c) Review depth over all errors on KronoDroid as the malware share varies from 10\% to 80\% under reweighting. The detector's predictions and the review depths for missed malware and false alarms stay fixed.}
    \label{fig:a1-appendix}
\end{figure*}

\section{Detection Performance over Time}
\label{appendix:f1-time}

Figure~\ref{fig:f1-time} breaks down the average F1 scores in \S\ref{subsec:setup} by deployment period.
The original detector, ADAPT, AL-uncertainty, Latent-TTT, and \ourmethod{} are evaluated on the same samples in each period.
Each update uses data from the preceding month on BODMAS, EMBER2024, and APIGraph, and from the preceding quarter on KronoDroid.

\smallskip
\topic{When the Choice of Update Matters.}
On BODMAS, all five reach their lowest F1 score in February 2020 and recover in March.
On EMBER2024, Latent-TTT reaches its lowest F1 of 0.67 in February 2024, while the other four score between 0.96 and 0.97 in that month.

The choice of update has different consequences on APIGraph and KronoDroid.
On APIGraph, ADAPT and AL-uncertainty both outperform the original detector in all 12 months of 2018.
In May, they score 0.72 and 0.73, respectively, compared with 0.54 for the original detector.
On KronoDroid, Latent-TTT falls below an F1 of 0.1 in 12 of 32 quarters, while AL-uncertainty stays above 0.1 throughout.
In the 2019 Q3 evaluation, \ourmethod{} scores 0.06 with ADAPT, compared with 0.17 for AL-uncertainty.
A deployment average can therefore hide periods in which the choice of update makes a substantial difference.
We evaluate those choices in \S\ref{subsec:case-study}.

\section{Additional Results on Uncertainty}
\label{appendix:a1-more}

We report how confident misses vary across deployment periods and how the malware share affects the review depth over all errors (Figure~\ref{fig:a1-appendix}).

\smallskip
\topic{Confident Misses over Time.}
For each period, we split the original detector's misses at a predicted malware probability of 0.05 (Figures~\ref{fig:a1-appendix}a and~\ref{fig:a1-appendix}b).
Confident misses make up more than half of all misses in 47 of the 48 months of APIGraph and in 11 of the 12 months of BODMAS, and in none of the 12 months of EMBER2024.
On KronoDroid, total misses peak at 951 in 2014 Q3, while confident misses peak at 341 in 2016 Q3.
The quarter with the most missed malware can therefore differ from the quarter with the most confident misses.

\smallskip
\topic{Malware Share and Aggregate Review Depth.}
For each KronoDroid quarter, we keep the detector's predictions fixed and compute the review depths of missed malware and false alarms against the correct predictions, using a malware share of 50\% in the pool.
We then vary the malware share from 10\% to 80\% and change only the weights of missed malware and false alarms in the aggregate (Proposition~\ref{prop:mixture}).
The mean aggregate depth across quarters falls from 0.431 to 0.383 (Figure~\ref{fig:a1-appendix}c).
The aggregate depth can therefore fall even when the review depth of missed malware stays the same.

\section{Case Studies by Family}
\label{appendix:a1-cases}

We describe the matched comparisons of \S\ref{subsec:a1-families} and examine how confidently missed malware differs from detected malware of the same family and quarter.
Table~\ref{tab:a1-cases} summarizes 24 pairs from eight KronoDroid families.
Each pair contains a sample that the original detector confidently classifies as benign and one that it detects.
AL-uncertainty and ADAPT also miss all 24 confidently missed samples.
We compare the original detector's scores, the antivirus detection ratios recorded in KronoDroid, and the available features and metadata.
The cited reports describe behavior documented for family variants, and the comparisons below describe the samples in our dataset.

\begin{table}[!htb]
    \caption{\textbf{Confident misses and their detected counterparts.} \emph{Conf. misses} counts all confident misses of each family during deployment, and \emph{Pairs} counts the selected comparisons. The malware score and antivirus detection ratio are medians for the missed and detected samples in each family's selected pairs.}
    \label{tab:a1-cases}
    \centering
    \footnotesize
    \setlength{\tabcolsep}{3pt}
    \resizebox{\linewidth}{!}{%
    \begin{tabular}{@{}llrrcc@{}}
        \toprule
        & & \textbf{Conf.} & & \textbf{Score} & \textbf{AV ratio (\%)} \\
        \textbf{Family} & \textbf{Type} & \textbf{misses} & \textbf{Pairs} & \textbf{missed / detected} & \textbf{missed / detected} \\
        \midrule
        Malap            & Spyware      & 460 & 3 & 0.033 / 0.918 & 44.6 / 45.5 \\
        Airpush/StopSMS  & Adware       & 421 & 6 & 0.042 / 0.873 & 32.8 / 35.4 \\
        Locker/SLocker   & Ransomware   & 396 & 3 & 0.020 / 0.973 & 45.3 / 49.1 \\
        FakeApp          & Mixed        & 202 & 1 & 0.027 / 0.852 & 43.1 / 51.6 \\
        Youmi            & Ad library   &  42 & 4 & 0.009 / 0.873 & 34.9 / 31.5 \\
        SMSreg           & Unwanted app &  39 & 3 & 0.000 / 0.999 & 43.1 / 47.7 \\
        FakeBank         & Banking      &  31 & 2 & 0.029 / 0.851 & 43.5 / 43.5 \\
        Dowgin           & Adware       &   6 & 2 & 0.011 / 0.966 & 44.3 / 44.3 \\
        \bottomrule
    \end{tabular}%
    }
\end{table}

\smallskip
\topic{Nearest Training Samples.}
To complement Table~\ref{tab:a1-cases}, we compare 1{,}500 confident misses and 1{,}500 detected samples from the same families against 1{,}024 benign and 1{,}024 malware training references.
The nearest benign reference is closer than the nearest malware reference for 850 of the 1{,}500 confident misses (56.7\%) and 284 of the 1{,}500 detected samples (18.9\%).
The cases below show confident misses that are closer to malware references.

\smallskip
\topic{Airpush/StopSMS}
is an advertising component that shows ads in device notifications and collects device information~\cite{fsecure2026airpush}.
In a 2013 Q1 pair, the missed sample lacks four permissions present in its detected counterpart: \texttt{ACCESS\_COARSE\_LOCATION}, \texttt{ACCESS\_FINE\_LOCATION}, \texttt{ACCESS\_WIFI\_STATE}, and \texttt{GET\_ACCOUNTS}.
The samples have malware scores of 0.022 and 0.823 and antivirus detection ratios of 36.36\% and 33.87\%, respectively.
Changing only those four permission features raises the missed sample's score to 0.039.
A separate 2013 Q3 pair outside the 24 has the same permission differences, and its missed sample matches a benign training sample on 418 of the 469 feature values.
Among the six missed samples in Table~\ref{tab:a1-cases}, two are closer to a benign reference, three are closer to a malware reference, and one is tied.
The missed sample has the higher antivirus detection ratio in two of the six pairs.

\smallskip
\topic{Locker/SLocker}
is ransomware that encrypts the files on a device and displays a ransom demand~\cite{fsecure2026slocker}.
In the three 2017 Q4 pairs, the metadata record zero services for each missed sample and 3, 11, and 1 for their respective detected counterparts.

\smallskip
\topic{SMSreg}
is marketed as a battery optimizer and collects device information,
including the device identifier and the GPS location~\cite{fsecure2026smsreg}.
Two of the three misses have nearest references, and both are closer to a malware reference.
One of them differs in 50 feature values from its nearest malware reference
and in 55 from its nearest benign one.
The detector scores it 0.000057 and its counterpart 0.999295,
and their detection ratios are 43.08\% and 47.69\%.
In all three pairs, the detection ratio is lower for the miss.

\smallskip
\topic{Youmi}
is an advertising library bundled with apps,
which sends an encoded device identifier with its ad requests~\cite{stevens2012investigating}.
In one 2013 Q1 pair, the files share a package name and have different hashes.
Both have 12 recorded activities, zero services, and two intent filters.
Their emulator traces record 6{,}582 and 9{,}293 system calls, respectively, and the detector assigns malware scores of 0.0101 and 0.9266.
The missed sample has the higher antivirus detection ratio (34.85\% versus 33.85\%).

\smallskip
\topic{Malap}
is a generic family of apps that steal data or install additional malware~\cite{mishra2025cluster}.
In the three pairs from 2014 Q2, every sample has one recorded service.
The median score is 0.033 for the misses and 0.918 for the counterparts,
and the median detection ratios are 44.62\% and 45.45\%.
One of the three missed samples differs from its nearest benign training sample in 54 feature values and from its nearest malware training sample in 50.

\smallskip
\topic{FakeBank}
is banking malware; a later variant intercepts calls to banks and connects them to scammers~\cite{symantec2018fakebank}.
In both FakeBank pairs, the missed sample is closer to its nearest malware sample than to its nearest benign sample.
They differ in 51 and 53 feature values from the former and in 55 and 54 from the latter.
The detector scores the two pairs 0.016 and 0.770, and 0.042 and 0.932.
The detection ratio is higher for the miss in one pair (43.94\% and 41.54\%)
and lower in the other (43.08\% and 45.45\%).

\smallskip
\topic{Dowgin}
is an advertising module bundled with apps,
which displays ads and can collect and transmit device information~\cite{fsecure2026dowgin}.
In one pair, the detector scores the two samples 0.0000 and 0.9745,
and their detection ratios are 45.45\% and 44.07\%.
In the other pair, the missed sample has the lower ratio.

\smallskip
\topic{FakeApp}
is a label for apps with various behaviors,
such as adware, the theft of credentials~\cite{symantec2018fakeapp}, and the imitation of financial apps.
The missed sample differs in 32 feature values from each of its nearest benign and its nearest malware reference.
The detector scores it 0.0274 and its counterpart 0.8523,
and their detection ratios are 43.08\% and 51.56\%.

Together, these cases show that confident misses can occur even among samples that are closer to malware references or have higher antivirus detection ratios than their detected counterparts.

\subsection{Family-Level False Negative Rates after ADAPT}
\label{appendix:adapt-family-fnr}

We extend the family-level comparison of \S\ref{subsec:a1-review} to all four datasets (Table~\ref{tab:adapt-family-fnr}).
In each update period, a family is \emph{exposed} if ADAPT assigns a benign pseudo-label to at least one of its malware samples.
In the following period, we group malware samples with known family labels by whether their family was exposed during the update.
We evaluate the original and ADAPT detectors on the same samples in each group.
For each detector and group, we compute the false negative rate by dividing the total number of false negatives by the total number of malware samples across evaluation periods.

After ADAPT, the false negative rate rises for exposed families on BODMAS and APIGraph, while it falls for both groups on EMBER2024 and KronoDroid.
On BODMAS, the rate rises by 1.77 points for exposed families and falls by 0.10 points for unexposed families.
On APIGraph, the rate rises in both groups, with a larger increase for exposed families (6.41 versus 4.14 points).
Measuring the effect of the incorrect pseudo-labels themselves would require comparing otherwise identical updates with and without those labels on the same evaluation samples.

\begin{table}[!htb]
    \centering
    \caption{\textbf{False negative rates of malware families before and after ADAPT},
    in the period after an update.
    A family is \emph{exposed} if ADAPT pseudo-labels one of its malware samples as benign.}
    \label{tab:adapt-family-fnr}
    \footnotesize
    \setlength{\tabcolsep}{3pt}
    \begin{adjustbox}{width=\linewidth}
    \begin{tabular}{@{}llrrrr@{}}
        \toprule
        \textbf{Dataset} & \textbf{Group} & $\boldsymbol{N}$
        & \textbf{Original (\%)} & \textbf{ADAPT (\%)} & $\boldsymbol{\Delta}$ \textbf{(pp)} \\
        \midrule
        BODMAS & Exposed   & 11{,}602  &  2.04 &  3.81 &  $+1.77$ \\
               & Unexposed & 32{,}724  &  1.96 &  1.87 &  $-0.10$ \\
        \addlinespace
        APIGraph & Exposed   & 1{,}764 & 14.46 & 20.86 &  $+6.41$ \\
                 & Unexposed & 4{,}374 &  6.68 & 10.81 &  $+4.14$ \\
        \addlinespace
        EMBER2024 & Exposed   & 332{,}898 &  6.10 &  5.05 &  $-1.05$ \\
                  & Unexposed & 359{,}597 &  3.34 &  3.12 &  $-0.22$ \\
        \addlinespace
        KronoDroid & Exposed   & 11{,}066 & 42.60 & 24.36 & $-18.24$ \\
                   & Unexposed & 11{,}946 & 26.32 & 15.08 & $-11.23$ \\
        \bottomrule
    \end{tabular}
    \end{adjustbox}
\end{table}

\section{Past-versus-Current Classifier}
\label{appendix:discriminator}

We describe how we train and validate the novelty classifier of \S\ref{subsec:a2-novelty} and how changes to its features, training period, and model affect the ranking of missed malware.

\smallskip
\topic{Training and Cross-Fitting.}
For each deployment period $t$, we train a linear classifier to distinguish the fixed initial reference set from the incoming pool $D_t$, giving the two sets equal total weight.
Given a sample's feature vector, the classifier predicts whether it comes from the initial reference set or the current pool.
For each of five folds, we use the other four to standardize the features and fit the classifier by stochastic gradient descent with logistic loss~\cite{pedregosa2011scikit}.
We use the held-out decision scores from both sets to compute AUC and those from the current pool to compute the review depth of the original detector's misses.

\smallskip
\topic{Validation on Held-out Data.}
We repeat the validation three times.
Each time, we divide the initial reference set into two groups and label one group \emph{past} and the other \emph{current}.
The mean AUCs are 0.497 on BODMAS, 0.500 on EMBER2024, 0.475 on APIGraph, and 0.501 on KronoDroid, close to the no-shift benchmark of 0.5 (Proposition~\ref{prop:novelty}).
The corresponding deployment AUCs are 0.792, 0.729, 0.879, and 0.964.
The classifier thus separates past and current samples more clearly in deployment than it separates two groups from the same past data.

\begin{table}[!htb]
    \centering
    \caption{\textbf{Robustness checks for the past-versus-current classifier.} Arrows show baseline $\to$ variant. Panel (b) excludes the first deployment period from both settings. AUC is averaged over periods, and review depth is weighted by the number of misses.}
    \label{tab:sgd-checks}
    \footnotesize
    \setlength{\tabcolsep}{4pt}
    \begin{tabular}{@{}lcc@{}}
        \toprule
        \textbf{Dataset} & \textbf{AUC} & \textbf{Review depth} \\
        \midrule
        \multicolumn{3}{@{}l}{\textbf{(a) Removing the top 10 features}} \\
        BODMAS     & $0.79 \to 0.79$ & $0.40 \to 0.40$ \\
        EMBER2024  & $0.73 \to 0.70$ & $0.52 \to 0.50$ \\
        APIGraph   & $0.88 \to 0.87$ & $0.68 \to 0.67$ \\
        KronoDroid & $0.96 \to 0.96$ & $0.49 \to 0.49$ \\
        \midrule
        \multicolumn{3}{@{}l}{\textbf{(b) Training on the preceding period}} \\
        BODMAS     & $0.80 \to 0.70$ & $0.41 \to 0.45$ \\
        EMBER2024  & $0.73 \to 0.71$ & $0.52 \to 0.51$ \\
        APIGraph   & $0.88 \to 0.88$ & $0.68 \to 0.69$ \\
        KronoDroid & $0.97 \to 0.95$ & $0.49 \to 0.48$ \\
        \bottomrule
    \end{tabular}
\end{table}

\smallskip
\topic{Features and Training Period.}
We first remove the ten features with the largest absolute coefficients in each training fold and refit the classifier (Table~\ref{tab:sgd-checks}a).
If removal makes a training vector identical to a held-out vector, we exclude that vector from training before refitting.
The review depth falls from 0.52 to 0.50 on EMBER2024 and from 0.68 to 0.67 on APIGraph.
We then train the classifier to distinguish the initial reference set from the preceding period and use it to score the current period (Table~\ref{tab:sgd-checks}b).
Both settings exclude the first deployment period so that they are evaluated on the same periods.
BODMAS has the largest drop in AUC, from 0.80 to 0.70, while its review depth moves from 0.41 to 0.45.
On APIGraph, missed malware still ranks behind the rest of the pool on average in both checks.

\smallskip
\topic{Gradient-Boosted Trees.}
On KronoDroid, we replace the linear classifier with gradient-boosted trees and measure the review depth of the same missed samples.
Mean AUC rises from 0.964 to 0.988, and review depth falls from 0.491 to 0.449.
The trees separate past and current samples better, while missed malware still ranks near the middle of the pool on average.

\section{Distance-Based Novelty}
\label{appendix:knn}

\begin{table}[!htb]
    \centering
    \caption{\textbf{Review depth under distance-based novelty.}
    We score each sample by its mean Euclidean distance to the $k$
    nearest samples in the initial training set.
    Review depth compares false negatives with the rest of their
    deployment period and is averaged across periods, weighted by
    the number of false negatives. Lower values indicate earlier review.}
    \label{tab:knn-novelty}
    \footnotesize
    \begin{tabular}{@{}lrrr@{}}
        \toprule
        & \multicolumn{3}{c}{Review depth $\bar{\rho}_n$} \\
        \cmidrule(lr){2-4}
        \textbf{Dataset} & $k=1$ & $k=5$ & $k=10$ \\
        \midrule
        BODMAS     & 0.224 & 0.245 & 0.257 \\
        EMBER2024  & 0.425 & 0.439 & 0.449 \\
        APIGraph   & 0.516 & 0.539 & 0.547 \\
        KronoDroid & 0.279 & 0.264 & 0.260 \\
        \bottomrule
    \end{tabular}
\end{table}

We compare the novelty score of \S\ref{subsec:a2-novelty} with a distance-based score and examine how the choice changes the ranking of missed malware.

\smallskip
\topic{Distance Score.}
Prior work uses distance to measure novelty~\cite{yang2021cade}.
We score each sample by its mean Euclidean distance to its $k$ nearest neighbors in the initial training set.
We compute review depth for $k = 1$, $5$, and $10$ (Table~\ref{tab:knn-novelty}).

\smallskip
\topic{Review Depth.}
The distance score ranks missed malware earlier than the past-versus-current classifier on all four datasets for every value of $k$ (Table~\ref{tab:a2-novelty}).
The largest change is on KronoDroid, where review depth falls from 0.491 to 0.260--0.279.
With distance, review depth is below 0.5 on BODMAS, EMBER2024, and KronoDroid for all three values of $k$.
On APIGraph, it falls from 0.676 to 0.516--0.547, and missed malware still ranks behind the rest of the pool on average.
Under the distance score, A2 thus holds on average on three of the four datasets,
as A1 does under uncertainty.
However, the average does not bring a false negative within the reach of a review.
A depth of 0.26 on KronoDroid still places a false negative
behind about 250 of the 950 samples of a quarter,
and a depth of 0.22 on BODMAS behind about 1{,}800 of the 8{,}000 samples of a month,
far more than the 50 samples that an analyst reviews.

\section{Cross-Detector Evaluation on KronoDroid}
\label{appendix:detector-dependence}

In \S\ref{subsec:a1-review}, we ask whether the same malware samples are missed across training runs and detector families.
Here we describe how we make that comparison on KronoDroid and examine whether the detectors also miss those samples with high confidence.

\smallskip
\topic{Training and Evaluation.}
We train three instances of the original neural architecture from scratch with seeds 1, 2, and 3.
For comparison, we train a plain MLP and a histogram-based gradient-boosted tree detector (HGB).
All detectors use the same 469 input features and the same balanced training set of 3{,}190 samples, with 1{,}595 benign and 1{,}595 malware samples.
We evaluate them without updates on the same 30{,}390 samples across 32 quarters.
The detectors are trained for 100 epochs with Adam, a learning rate of 0.003, and a batch size of 4{,}000.
The plain MLP has two hidden layers of widths 256 and 128 and uses seed 1.
HGB uses a learning rate of 0.1, 200 boosting iterations, and seed 1, with early stopping disabled.

\begin{table}[!htb]
    \centering
    \caption{\textbf{Cross-detector overlap on KronoDroid.}
    Both groups are defined by the three runs of the original neural architecture.
    Percentages use the group size in the column header.
    Miss counts include confident misses.}
    \label{tab:kronodroid-detector-dependence}
    \footnotesize
    \setlength{\tabcolsep}{3pt}
    \begin{tabular}{@{}lrrr@{}}
        \toprule
        & & \multicolumn{2}{c}{\textbf{HGB}} \\
        \cmidrule(l){3-4}
        \textbf{Shared by all three runs} & \textbf{Total} & \textbf{False negative} & \textbf{Confident miss} \\
        \midrule
        False negatives & 2{,}413 & 1{,}747 (72.4\%) & 1{,}647 (68.3\%) \\
        Confident misses & 43 & 33 (76.7\%) & 31 (72.1\%) \\
        \bottomrule
    \end{tabular}
\end{table}

\smallskip
\topic{Misses Shared Across Detectors.}
We count a malware sample as missed if its predicted malware probability is below 0.5 and as confidently missed if that probability is at most 0.05.
The three runs of the original architecture miss the same 2{,}413 samples, including 43 that all three miss with high confidence.
Table~\ref{tab:kronodroid-detector-dependence} shows how often HGB misses the samples of each group.
Both detectors miss most of the 2{,}413 shared misses, but HGB misses 68.3\% of them with high confidence and the plain MLP misses 11.5\% with high confidence.
Among the 43 samples confidently missed in all three runs, HGB confidently misses 31, and the plain MLP confidently misses all 43.
The same malware can thus be missed across detector families, and how confidently it is missed depends on the detector.

\section{Validation on Controlled Data}
\label{appendix:controlled}

We use controlled changes to measure when the signals respond and to show how the false negative rate can rise while both signals stay fixed.

\begin{table}[!htb]
    \caption{\textbf{Sensitivity of the signals to controlled perturbations.}
    Pearson and Spearman correlations between each signal and the perturbation strength.
    All Pearson correlations have $p < 10^{-10}$.}
    \label{tab:synthetic}
    \centering
    \footnotesize
    \setlength{\tabcolsep}{4pt}
    \begin{tabular}{@{}lcccc@{}}
        \toprule
        & \multicolumn{2}{c}{\textbf{Feature change}} & \multicolumn{2}{c}{\textbf{Relationship change}} \\
        \cmidrule(lr){2-3}\cmidrule(l){4-5}
        \textbf{Signal} & \textbf{Pearson} & \textbf{Spearman} & \textbf{Pearson} & \textbf{Spearman} \\
        \midrule
        MMD               & 0.99 & 0.99 & 0.97 & 0.99 \\
        Domain classifier & 0.78 & 0.76 & 0.99 & 0.99 \\
        C2ST              & 0.87 & 0.94 & 0.87 & 0.88 \\
        Entropy           & --   & --   & 0.98 & 0.98 \\
        \bottomrule
    \end{tabular}
\end{table}

\smallskip
\topic{Changes with a Footprint.}
We add Gaussian noise to the features~\cite{rabanser2019failing} and separately vary the feature--label relationship in a synthetic classification process~\cite{arjovsky2020invariant}.
Table~\ref{tab:synthetic} reports how closely each signal tracks the strength of each change.
For the feature perturbation, the Pearson correlations of MMD, the domain classifier, and the classifier two-sample test (C2ST) range from 0.78 to 0.99.
For the change in the feature--label relationship, the Pearson correlation of mean entropy is 0.98.

\smallskip
\topic{Changes without a Footprint.}
We illustrate Proposition~\ref{prop:footprint} with 512 inputs from KronoDroid in 2014 Q3.
We hold the inputs and the detector's predictions fixed and change the probability of being malware for 115 inputs.
We raise that probability for inputs predicted as benign and lower it for inputs predicted as malware, keeping the expected malware share fixed.
The expected false negative rate rises from 78.83\% to 81.51\%, while MMD$^2$ stays at 0.098999 and mean entropy at 0.681110.
An increase in missed malware can therefore leave both signals unchanged.
In \S\ref{subsec:a2-novelty}, we measure where missed malware ranks in deployment.

\section{Existing Measures of Reliability}
\label{appendix:measures}

\noindent
Table~\ref{tab:definitions} lists the five measures
that we compute on KronoDroid in \S\ref{subsec:challenges}:
for each, what its value tells a defender,
and what it does not tell about the missed malware.
We compute calibration and selective classification
with the initial detector over all samples of the deployment.
For failure prediction, we compute the AUROC of the errors
against the correct predictions in each quarter, at a malware share of 10\%,
and average it over the quarters;
the review depth of the missed malware is from the same setting.
For risk estimation, we take 2018 Q2,
in which the detector updated by Latent-TTT misses
one of the 1{,}427 malware samples among 1{,}596 samples,
and draw two labels at random.
For the performance over time,
we average the F1 score of each technique over the quarters.

\begin{table}[H]
    \caption{\textbf{What the existing measures of reliability tell on KronoDroid.}
    \emph{Shows} is what the value of a measure tells a defender,
    and \emph{Hides} a fact about the missed malware that this value does not show.}
    \label{tab:definitions}
    \centering
    \footnotesize
    \setlength{\tabcolsep}{5pt}
    \begin{tabular}{@{}l>{\raggedright\arraybackslash}p{0.80\linewidth}@{}}
        \toprule
        \multicolumn{2}{@{}l}{\emph{How many errors the detector makes}} \\
        \addlinespace[3pt]
        \multicolumn{2}{@{}l}{\textbf{Performance over time}~\cite{pendlebury2019tesseract}} \\
        \quad Shows & An F1 score of 0.51--0.74 for the techniques over the deployment \\
        \quad Hides & 431 malware samples stay missed after every technique \\
        \addlinespace[3pt]
        \multicolumn{2}{@{}l}{\textbf{Risk estimation}~\cite{kossen2021active, garg2022leveraging}} \\
        \quad Shows & The miss rate from 2 labels, within 2 points w.p.\ 98.76\% \\
        \quad Hides & Which samples are missed: the 2 labels contain one w.p.\ 0.13\% \\
        \midrule
        \multicolumn{2}{@{}p{\linewidth}@{}}{\emph{How well its confidence separates the errors from the correct predictions}} \\
        \addlinespace[3pt]
        \multicolumn{2}{@{}l}{\textbf{Calibration}~\cite{guo2017calibration, li2021uncertainty}} \\
        \quad Shows & An ECE of 0.166 between the confidence and the accuracy (0 is perfect) \\
        \quad Hides & 24.7\% of the missed malware is missed with a confidence $\geq$ 0.95 \\
        \addlinespace[3pt]
        \multicolumn{2}{@{}l}{\textbf{Failure prediction}~\cite{hendrycks2017baseline, herzog2025aurora}} \\
        \quad Shows & An AUROC of 0.528 of the errors against the correct predictions (0.5 is chance) \\
        \quad Hides & How the missed malware ranks, apart from the false alarms: a review depth of 0.398 \\
        \addlinespace[3pt]
        \multicolumn{2}{@{}l}{\textbf{Selective classification}~\cite{geifman2017selective, barbero2022transcending}} \\
        \quad Shows & Rejecting the least confident half lowers the error rate by 39.55\% \\
        \quad Hides & 29.49\% of the missed malware remains among the kept predictions \\
        \bottomrule
    \end{tabular}
\end{table}

\section{Details of \ourmethod{}}
\label{appendix:dass}

\noindent
We describe how we build the test instrument of \S\ref{subsec:case-study}
and how its results change with its configuration.

\begin{figure*}[!t]
  \centering
  \includegraphics[width=0.95\linewidth]{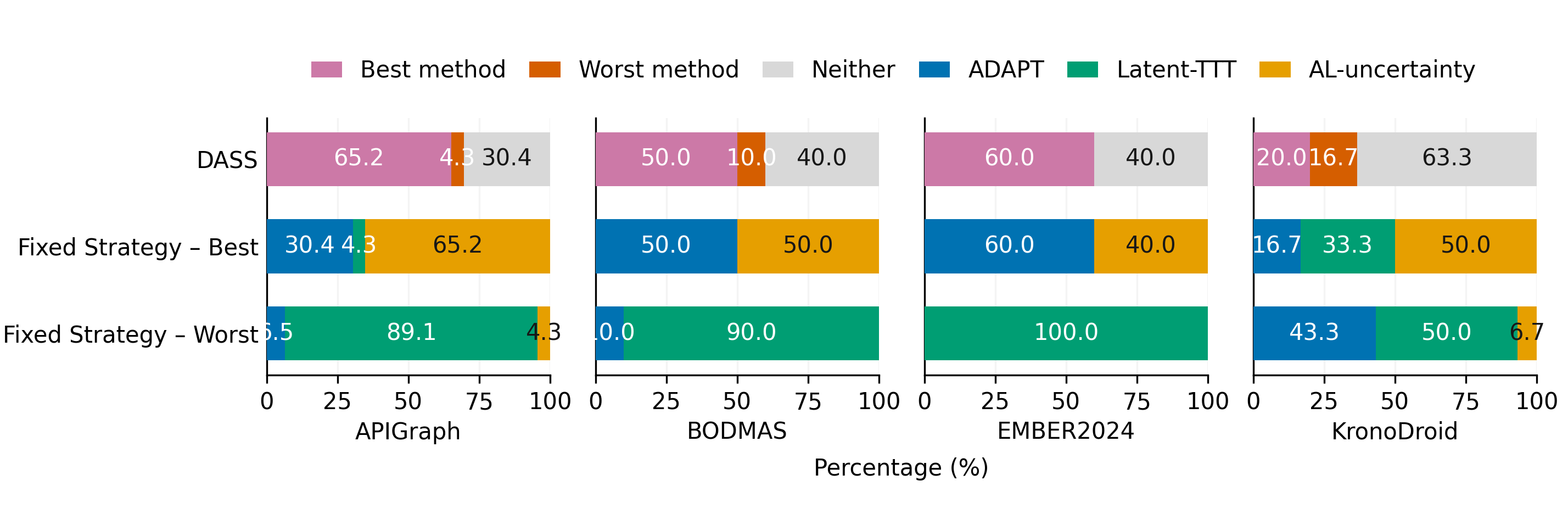}
  \caption{\textbf{Selections of \ourmethod{}.}
  \ourmethod{} (top row): the share of periods in which it selects the best technique, the worst one, or neither.
  The other two bars show which technique is most often the best and the worst.}
  \label{fig:selection}
\end{figure*}

\subsection{Rules and Thresholds}
\label{appendix:dass-rules}

\SetKwInput{Require}{Require}
\SetKwInput{Ensure}{Ensure}
\SetKwIF{If}{ElseIf}{Else}{if}{then}{else if}{else}{end if}
\SetKwProg{Fn}{Function}{:}{}

\begin{algorithm}[!tbp]
\caption{\ourmethod{}: the test instrument driven by both signals}
\label{alg:dass}
\LinesNumbered
\Require{Initial detector $f_0$, training data $D_0$, incoming samples $D_t$, thresholds $\tau$, review budget $B$, and saved MMD$^2$ score $v_t$ ($v_t=\varnothing$ if unavailable)}
\Ensure{Detector $f_{t+1}$ for the next period}
\BlankLine
\Fn{$\operatorname{UpdateModel}(f_0, D_0, D_t, \tau, B, v_t)$}{
    $(s_{\mathrm{nov}}, s_{\mathrm{unc}}) \leftarrow \operatorname{ComputeSignals}(f_0, D_0, D_t, v_t)$\;
    $(r_{\mathrm{nov}}, r_{\mathrm{unc}}) \leftarrow \operatorname{MapToLevel}(s_{\mathrm{nov}}, s_{\mathrm{unc}}, \tau)$\;
    $m_t \leftarrow \operatorname{SelectTechnique}(r_{\mathrm{nov}}, r_{\mathrm{unc}})$\;
    $f_{t+1} \leftarrow \operatorname{ApplyUpdate}(m_t, f_0, D_0, D_t, B)$\;
    \textbf{return} $f_{t+1}$\;
}
\BlankLine
\Fn{$\operatorname{ComputeSignals}(f_0, D_0, D_t, v_t)$}{
    $D_j^{(c)} \leftarrow \{x \in D_j : \hat{y}_0(x) = c\}$
        for $j \in \{0,t\}$ and $c \in \{0,1\}$\;
    $s_{\mathrm{unc}} \leftarrow
        \frac{1}{2}\sum_{c=0}^{1}
        \frac{1}{|D_t^{(c)}|}
        \sum_{x \in D_t^{(c)}} u_0(x)$\;
    \eIf{$v_t \neq \varnothing$}{
        $s_{\mathrm{nov}} \leftarrow v_t$\;
    }{
        $s_{\mathrm{nov}} \leftarrow
            \frac{1}{2}\sum_{c=0}^{1}
            \mathrm{MMD}^2(D_0^{(c)}, D_t^{(c)})$\;
    }
    \textbf{return} $(s_{\mathrm{nov}}, s_{\mathrm{unc}})$\;
}
\BlankLine
\Fn{$\operatorname{SelectTechnique}(r_{\mathrm{nov}}, r_{\mathrm{unc}})$}{
    \If{$r_{\mathrm{nov}} = \mathrm{extreme}$ \textbf{or} $r_{\mathrm{unc}} = \mathrm{extreme}$}{
        \textbf{return} $\mathrm{AL}$\;
    }
    \ElseIf{$r_{\mathrm{nov}} = \mathrm{low}$}{
        \textbf{return} $\mathrm{ADAPT}$\;
    }
    \ElseIf{$r_{\mathrm{nov}} = \mathrm{high}$ \textbf{and} $r_{\mathrm{unc}} = \mathrm{low}$}{
        \textbf{return} $\mathrm{Latent\mbox{-}TTT}$\;
    }
    \ElseIf{$r_{\mathrm{unc}} = \mathrm{high}$}{
        \textbf{return} $\mathrm{AL}$\;
    }
}
\BlankLine
\Fn{$\operatorname{ApplyUpdate}(m, f_0, D_0, D_t, B)$}{
    \If{$m = \mathrm{ADAPT}$}{
        \textbf{return} $\operatorname{ADAPT}(f_0, D_t)$\;
    }
    \ElseIf{$m = \mathrm{Latent\mbox{-}TTT}$}{
        \textbf{return} $\operatorname{LatentTTT}(f_0, D_t)$\;
    }
    \ElseIf{$m = \mathrm{AL}$}{
        $Q_t \leftarrow \operatorname{SelectUncertain}(f_0, D_t, B)$\;
        $Y(Q_t) \leftarrow \operatorname{RequestLabels}(Q_t)$\;
        \textbf{return} $\operatorname{Finetune}\bigl(f_0,\, D_0 \cup (Q_t, Y(Q_t))\bigr)$\;
    }
}
\end{algorithm}

\topic{Signals.}
\ourmethod{} computes the two signals once per period.
The MMD$^2$ measures how far the features of the incoming samples
have moved from the training data,
and the mean entropy how uncertain the detector is about them.
We compute each signal separately for the samples
that the detector predicts as benign and as malware,
and give the two groups equal weight.
For the MMD$^2$, we compare each group with the same group of the training data.
On KronoDroid, the MMD$^2$ uses all 469 features of the detector (\S\ref{subsec:setup});
with the 462 features of the novelty score,
\ourmethod{} makes the same selection in every quarter.

\begin{table}[H]
    \caption{\textbf{Best technique per signal level on KronoDroid.}
    \emph{Mean} is the mean gain in the F1 score over the initial detector,
    and \emph{Tail} the gain on the worst 20\% of the quarters of the group.}
    \label{tab:regimes}
    \centering
    \footnotesize
    \setlength{\tabcolsep}{5pt}
    \begin{tabular}{@{}lllcc@{}}
        \toprule
        \textbf{MMD} & \textbf{Entropy} & \textbf{Best technique} & \textbf{Mean} & \textbf{Tail} \\
        \midrule
        low    & low    & ADAPT      & 0.10 & 0.03 \\
        low    & high  & ADAPT      & 0.34 & 0.21 \\
        high  & low    & Latent-TTT & 0.41 & 0.37 \\
        high  & high  & AL         & 0.36 & 0.13 \\
        extreme & --      & AL         & 0.47 & 0.04 \\
        --      & extreme & AL         & 0.39 & 0.16 \\
        \bottomrule
    \end{tabular}
\end{table}

\smallskip
\topic{Deriving the Rules.}
We group the 32 quarters of KronoDroid into three levels of each signal,
low, high, and extreme, by the quantiles of the signal;
the top 10\% of a signal is extreme.
For each group, Table~\ref{tab:regimes} reports the technique
with the largest mean gain in the F1 score over the initial detector,
among the techniques whose gain is not negative on the worst fifth of the quarters.
This gives the rules of Table~\ref{tab:dass-rules}:
ADAPT when the MMD$^2$ is low,
Latent-TTT when the MMD$^2$ is high and the entropy is low,
and AL when both are high or either is extreme.
The rules are derived in hindsight from the whole deployment of KronoDroid.
We repeat the derivation on its first 16 quarters alone
and evaluate both sets of rules on the other 16.
For each quarter of the second half, we take the quarters of the first half
at the same levels of the two signals and select the technique that is the best on them.
The two sets of rules agree in one of the 16 quarters.
When both signals are low (9 quarters), the rules of the first half run AL instead of ADAPT.
When a signal is extreme (6 quarters), they run Latent-TTT or ADAPT instead of AL.
The rules of the first half reach an F1 score of 0.59
and select the best technique in 8 and the worst in 4 of the 16 quarters,
against 0.55, 5, and 3 for the rules that we use.

\smallskip
\topic{Setting the Thresholds.}
The rules state which technique to run at which level of the signals;
the thresholds state what a level is on a given dataset.
We set the thresholds on the training data $D_0$
and the first two periods of deployment, $D_1$ and $D_2$,
so that they use no label of a later period.
A signal is high above the 90th percentile for the MMD$^2$
and above the 20th percentile for the entropy,
and extreme when it exceeds the maximum of these periods.
For each dataset, we keep these thresholds fixed in all later periods.

\noindent
Algorithm~\ref{alg:dass} shows how \ourmethod{} maps the signals to a technique and applies it.
As in \S\ref{subsec:setup}, each technique fine-tunes the initial detector $f_0$,
and not the detector of the preceding period.

\subsection{Latent and Input Masking for TTT}
\label{appendix:dass-ttt}

\noindent
For TTT, we use latent masking (\S\ref{subsec:setup}).
Compared with input masking, it raises the F1 score
by 0.16 on BODMAS and by 0.66 on EMBER2024,
and lowers it by 0.09 on APIGraph (Table~\ref{tab:latent-ttt}).
On EMBER2024 and KronoDroid, both remain below the initial detector.

\begin{table}[H]
    \caption{\textbf{F1 scores of TTT with latent and with input masking.}}
    \label{tab:latent-ttt}
    \centering
    \footnotesize
    \setlength{\tabcolsep}{5pt}
    \begin{tabular}{@{}lccc@{}}
        \toprule
        \textbf{Dataset} & \textbf{Latent masking} & \textbf{Input masking} & \textbf{Initial detector} \\
        \midrule
        BODMAS     & 0.96 & 0.80 & 0.96 \\
        EMBER2024  & 0.86 & 0.20 & 0.96 \\
        APIGraph   & 0.83 & 0.92 & 0.79 \\
        KronoDroid & 0.51 & 0.51 & 0.62 \\
        \bottomrule
    \end{tabular}
\end{table}

\subsection{Detection Performance and Selection}
\label{appendix:dass-f1}

\noindent
Table~\ref{tab:dass-f1-full} compares \ourmethod{} with the three techniques,
the initial detector, and three other selections:
a uniformly random one, XVSelect~\cite{bakirov2021automated},
and the Oracle, which selects the best technique of the next period in hindsight.
XVSelect needs the labels of every sample of a period
(Table~\ref{tab:dass-labels}).
Figure~\ref{fig:selection} shows how often \ourmethod{} selects the best and the worst technique.
On KronoDroid, it selects the best one in 20.0\% of the periods and the worst in 16.7\%.

\begin{table}[H]
    \caption{\textbf{F1 scores of \ourmethod{}, of other selections, and of the techniques.}
    \emph{XVSelect} selects by 5-fold cross-validation on the fully labeled samples of the current period.
    \emph{Regret} is the gap between \ourmethod{} and the Oracle.}
    \label{tab:dass-f1-full}
    \centering
    \footnotesize
    \setlength{\tabcolsep}{2.5pt}
    \begin{adjustbox}{width=\linewidth}
    \begin{tabular}{@{}lccccc|cccc@{}}
        \toprule
        & \multicolumn{5}{c|}{\textbf{Selection}} & \multicolumn{4}{c}{\textbf{Technique}} \\
        \cmidrule(lr){2-6}\cmidrule(l){7-10}
        \textbf{Dataset} & \textbf{\ourmethod{}} & \textbf{XVSel.} & \textbf{Oracle} & \textbf{Rand.} & \textbf{Regret}
        & \textbf{ADAPT} & \textbf{L-TTT} & \textbf{AL} & \textbf{Initial} \\
        \midrule
        BODMAS     & 0.97 & 0.97 & 0.97 & 0.97 & $<$0.01 & 0.97 & 0.96 & 0.97 & 0.96 \\
        EMBER2024  & 0.96 & 0.96 & 0.96 & 0.93 & $<$0.01 & 0.96 & 0.86 & 0.96 & 0.96 \\
        APIGraph   & 0.90 & 0.90 & 0.90 & 0.87 & $<$0.01 & 0.89 & 0.83 & 0.90 & 0.79 \\
        KronoDroid & 0.71 & 0.71 & 0.79 & 0.64 & 0.08    & 0.68 & 0.51 & 0.74 & 0.62 \\
        \bottomrule
    \end{tabular}
    \end{adjustbox}
\end{table}

\begin{table}[H]
    \caption{\textbf{Labels used during deployment.}
    \ourmethod{} uses 50 labels in the periods in which it runs AL,
    and AL uses 50 in every period.
    XVSelect uses the labels of all samples of each period.}
    \label{tab:dass-labels}
    \centering
    \footnotesize
    \setlength{\tabcolsep}{4pt}
    \begin{tabular}{@{}lrrrr@{}}
        \toprule
        \textbf{Dataset} & \textbf{Periods} & \textbf{\ourmethod{}} & \textbf{AL} & \textbf{XVSelect} \\
        \midrule
        BODMAS     & 11 & 400 & 550       & 88{,}126 \\
        EMBER2024  & 11 & 200 & 550       & 2{,}097{,}595 \\
        APIGraph   & 47 & 2{,}050 & 2{,}350 & 166{,}575 \\
        KronoDroid & 31 & 800 & 1{,}550   & 29{,}784 \\
        \bottomrule
    \end{tabular}
\end{table}

\smallskip
\topic{Selection with Few Labels.}
On KronoDroid, we also test whether a small labeled sample from the current period helps select an update.
For each random draw, we choose the technique with the highest F1 on the labeled sample and check whether it also has the highest F1 in the next period.
The selection matches the best next-period technique in 36.64\% of the updates on average with 5 labels and in 46.07\% with 50 labels.

\subsection{Configuration}
\label{appendix:dass-config}

\noindent
We examine whether the results of \S\ref{subsec:dass-eval}
depend on how we configure \ourmethod{}.
For each configuration, we report the detection performance and the selections
(Tables~\ref{tab:dass-single}--\ref{tab:dass-protocol})
and the discoverability of the persistent misses (Table~\ref{tab:dass-disc-config}).
No configuration reaches a mean discoverability above 51.06\%,
and each has a period without a chance.

\begin{table}[H]
    \caption{\textbf{Discoverability under other configurations of \ourmethod{}.}
    \emph{Reviewed} counts the periods with a persistent miss in which \ourmethod{} requests labels,
    and \emph{Mean} is over all such periods.
    A single signal excludes the variant that requests labels in every period.}
    \label{tab:dass-disc-config}
    \centering
    \footnotesize
    \setlength{\tabcolsep}{2.6pt}
    \begin{adjustbox}{width=\linewidth}
    \begin{tabular}{@{}llrrrr@{}}
        \toprule
        \textbf{Dataset} & \textbf{Configuration} & \textbf{Labels} & \textbf{Reviewed} & \textbf{Mean} & $\geq$ \textbf{95\%} \\
        \midrule
        KronoDroid & Full                  & 800       & 9/13     & 24.35\%         & 3/13 \\
                   & 81 thresholds         & 800--900  & 9--10/13 & 24.35--31.07\%  & 3/13 \\
                   & Thresholds per period & 900       & 8/13     & 15.69\%         & 1/13 \\
                   & MMD per cluster       & 650       & 8/13     & 16.65\%         & 2/13 \\
                   & MMD only              & 250--400  & 1--3/13  & 7.69--15.69\%   & 1/13 \\
                   & Entropy only          & 550--650  & 7--8/13  & 15.38--16.65\%  & 2/13 \\
        \midrule
        APIGraph   & Full                  & 2{,}050   & 41/47    & 51.06\%         & 24/47 \\
                   & 81 thresholds         & 2{,}050--2{,}100 & 41--42/47 & 51.06\% & 24/47 \\
                   & Thresholds per period & 1{,}550   & 31/47    & 36.17\%         & 17/47 \\
        \midrule
        BODMAS     & Full                  & 400       & 8/11     & 36.36\%         & 4/11 \\
                   & 81 thresholds         & 400--450  & 8--9/11  & 36.36--45.45\%  & 4--5/11 \\
                   & Thresholds per period & 250       & 5/11     & 18.18\%         & 2/11 \\
        \midrule
        EMBER2024  & Full                  & 200       & 4/11     & 18.18\%         & 2/11 \\
                   & 81 thresholds         & 200--350  & 4--7/11  & 18.18\%         & 2/11 \\
                   & Thresholds per period & 250       & 5/11     & 18.18\%         & 2/11 \\
        \bottomrule
    \end{tabular}
    \end{adjustbox}
\end{table}

\smallskip
\topic{Signals.}
We first use one signal instead of two,
and fix the missing signal to the level that gives each variant its best result
(Table~\ref{tab:dass-single}).
The two signals together select the best technique as often as the better single signal
on EMBER2024 and APIGraph, and less often on BODMAS and KronoDroid,
where the share is 20.0\% with both signals and 50.0\% with one.
We then keep the rules and replace the signals on BODMAS (Table~\ref{tab:dass-pairs}).
The five pairs select the best technique in 7 to 9 of the 12 periods.

\begin{table}[H]
    \caption{\textbf{\ourmethod{} with one signal.}
    For each dataset, the better of the two single signals.
    \emph{Best} and \emph{Worst} are the shares of periods
    in which the selected technique is the best and the worst.}
    \label{tab:dass-single}
    \centering
    \footnotesize
    \setlength{\tabcolsep}{3.5pt}
    \begin{tabular}{@{}lrrcrr@{}}
        \toprule
        & \multicolumn{2}{c}{\textbf{Both signals}} & \multicolumn{3}{c}{\textbf{Best single signal}} \\
        \cmidrule(lr){2-3}\cmidrule(l){4-6}
        \textbf{Dataset} & \textbf{Best} & \textbf{Worst} & \textbf{Signal} & \textbf{Best} & \textbf{Worst} \\
        \midrule
        BODMAS     & 50.0\% & 10.0\% & MMD           & 60.0\% & 0.0\% \\
        EMBER2024  & 60.0\% &  0.0\% & Either        & 60.0\% & 0.0\% \\
        APIGraph   & 65.2\% &  4.3\% & Either        & 65.2\% & 4.3\% \\
        KronoDroid & 20.0\% & 16.7\% & Either        & 50.0\% & 6.7\% \\
        \bottomrule
    \end{tabular}
\end{table}

\begin{table}[H]
    \caption{\textbf{Other pairs of signals on BODMAS.}
    The number of the 12 periods in which \ourmethod{} selects the best technique,
    the worst one, or one whose F1 score falls below 0.1.}
    \label{tab:dass-pairs}
    \centering
    \footnotesize
    \setlength{\tabcolsep}{5pt}
    \begin{tabular}{@{}llccc@{}}
        \toprule
        \textbf{Signal for A2} & \textbf{Signal for A1} & \textbf{Best} & \textbf{Worst} & \textbf{Fail.} \\
        \midrule
        C2ST   & C2ST       & 9 & 1 & 0 \\
        Domain classifier & Domain classifier & 8 & 0 & 0 \\
        MMD    & Confidence & 9 & 1 & 0 \\
        MMD    & Margin     & 7 & 1 & 0 \\
        MMD    & Entropy    & 9 & 1 & 0 \\
        \bottomrule
    \end{tabular}
\end{table}

\smallskip
\topic{Thresholds.}
We compare the thresholds that we set once
with thresholds that we set anew from the two preceding periods
(Table~\ref{tab:dass-ablation}).
The share of best selections rises on BODMAS and KronoDroid
and falls on APIGraph and EMBER2024.
The F1 score changes by less than 0.01 on every dataset,
and the number of periods with an F1 score below 0.1 does not change.
We also vary the two thresholds of both signals over 81 combinations
(Table~\ref{tab:dass-thresholds}).
The F1 score changes by less than 0.01 on every dataset.
On KronoDroid, it ranges from 0.703 to 0.709,
every combination has one quarter with an F1 score below 0.1,
and \ourmethod{} requests 800 to 900 labels, i.e., in 16 to 18 of the 31 quarters.

\begin{table}[H]
    \caption{\textbf{Configurations of \ourmethod{}.}
    Each block compares the configuration that we use (\emph{Full}) with one change.
    \emph{Fail.} counts the periods with an F1 score below 0.1.}
    \label{tab:dass-ablation}
    \centering
    \footnotesize
    \setlength{\tabcolsep}{3pt}
    \begin{tabular}{@{}llrrrr@{}}
        \toprule
        \textbf{Dataset} & \textbf{Configuration} & \textbf{F1} & \textbf{Best} & \textbf{Worst} & \textbf{Fail.} \\
        \midrule
        KronoDroid & Full                     & 0.706 & 20.0\% & 16.7\% & 1/32 \\
                   & Thresholds per period    & 0.715 & 26.7\% & 13.3\% & 1/32 \\
                   & MMD per cluster          & 0.692 & 10.0\% & 23.3\% & 1/32 \\
        \midrule
        APIGraph   & Full                     & 0.902 & 65.2\% &  4.3\% & 0/48 \\
                   & Thresholds per period    & 0.894 & 54.3\% & 10.9\% & 0/48 \\
        \midrule
        BODMAS     & Full                     & 0.969 & 50.0\% & 10.0\% & 0/12 \\
                   & Thresholds per period    & 0.970 & 60.0\% & 10.0\% & 0/12 \\
        \midrule
        EMBER2024  & Full                     & 0.962 & 60.0\% &  0.0\% & 0/12 \\
                   & Thresholds per period    & 0.962 & 10.0\% &  0.0\% & 0/12 \\
        \bottomrule
    \end{tabular}
\end{table}

\begin{table}[H]
    \caption{\textbf{Sensitivity to the thresholds.}
    The range over 81 combinations of the two thresholds of both signals.}
    \label{tab:dass-thresholds}
    \centering
    \footnotesize
    \setlength{\tabcolsep}{3.5pt}
    \begin{tabular}{@{}lrrrr@{}}
        \toprule
        \textbf{Dataset} & \textbf{F1} & \textbf{Worst} & \textbf{Fail.} & \textbf{Labels} \\
        \midrule
        BODMAS     & 0.969--0.970 & 0--10.0\%    & 0 & 400--450 \\
        EMBER2024  & 0.962        & 0\%          & 0 & 200--350 \\
        APIGraph   & 0.901--0.902 & 4.3--6.5\%   & 0 & 2{,}050--2{,}100 \\
        KronoDroid & 0.703--0.709 & 10.0--16.7\% & 1 & 800--900 \\
        \bottomrule
    \end{tabular}
\end{table}

\smallskip
\topic{A Finer Signal.}
We compute the MMD$^2$ per cluster of the feature space
and keep the entropy, the rules, and the techniques.
On KronoDroid, the F1 score falls from 0.706 to 0.692,
and the share of best selections from 20.0\% to 10.0\% (Table~\ref{tab:dass-ablation}).
In 2014 Q2, the case of \S\ref{subsec:dass-failures},
this variant still runs AL.

\smallskip
\topic{Runtime.}
\ourmethod{} takes 7.54 to 119.20 seconds per period on average
(Table~\ref{tab:dass-protocol}),
less than XVSelect on three of the four datasets.

\begin{table}[H]
    \caption{\textbf{Runtime of \ourmethod{}} and of the techniques,
    as the average per period in seconds.}
    \label{tab:dass-protocol}
    \centering
    \footnotesize
    \setlength{\tabcolsep}{4pt}
    \begin{tabular}{@{}lrrrrr@{}}
        \toprule
        \textbf{Dataset} & \textbf{\ourmethod{}} & \textbf{ADAPT} & \textbf{L-TTT} & \textbf{AL} & \textbf{XVSelect} \\
        \midrule
        BODMAS     & 30.88  & 6.78  & 4.07  & 9.23  & 55.79 \\
        EMBER2024  & 119.20 & 77.60 & 51.88 & 54.21 & 354.73 \\
        APIGraph   & 51.61  & 7.15  & 5.97  & 11.72 & 49.73 \\
        KronoDroid & 7.54   & 2.61  & 2.09  & 7.21  & 37.24 \\
        \bottomrule
    \end{tabular}
\end{table}

\end{document}